# A DNA biomechanics-based Raman platform tracks the dynamics of macrophage activation

V. Mussi[1*#], C. Durastanti[2*], A. Convertino[1], M. Ledda[3], G. Gramigna[3], A. Lisi[3]

[1]Institute of Microelectronics and Microsystems, National Research Council, IMM-CNR, Rome, Italy
[2]Department of Basic and Applied Sciences for Engineering, SBAI, Sapienza University of Rome, Italy
[3]Institute of Translational Pharmacology, National Research Council, IFT-CNR, Rome, Italy

[*]*These two authors contributed equally*
[#] *Corresponding author: valentina.mussi@cnr.it*

# Abstract

Macrophages are versatile innate immune cells that polarize into two main categories, pro-inflammatory M1 (fighting pathogens and tumors) or tissue-regenerating M2 phenotypes depending on environmental signals. Here, we used an optical sensing platform based on a mat of disordered metal coated silicon nanowires for the rapid and label-free vibrational analysis and classification of genomic DNA from different macrophage phenotypes. By combining simple drop-casting with fast Raman mapping and supervised multivariate statistical analysis, we exploit unique nanostructure–biomolecule interactions to probe structural, mechanical and conformational DNA properties that are expected to reflect upstream epigenetic modifications. Furthermore, tracking the temporal dynamics of M0-to-M1 polarization during chemical activation, we monitor cell population evolution and identify a candidate turning point at about 15 hours. This approach shifts the focus from pure biochemical characterization to biomechanical observation, opening new perspectives for studying other biomolecules, such as proteins, whose conformation and aggregation are central to biological function and neurodegenerative diseases.

# Main

Macrophages are plastic cells of the innate immune system, capable of reprogramming their functional profile in response to microenvironmental stimuli, commonly described through the M1 (pro-inflammatory/classical) to M2 (anti-inflammatory/alternative) polarization spectrum[1]. This adaptive capacity is fundamental for tissue homeostasis, pathogen response and wound healing[2]. However, dysfunctional polarization underlies numerous chronic pathologies, including autoimmune diseases[3], fibrosis and cancer[4, 5], and can also drive low-grade chronic inflammation, which in turn acts as a trigger for cardiovascular diseases, such as atherosclerosis[6], and metabolic disorders, such as obesity and type 2 diabetes[7]. Despite recent advances, the intracellular signalling networks and epigenetic modifications that determine macrophage polarization are not yet fully elucidated. In particular, the epigenetic regulation of macrophage polarization acts mainly through histone modifications in chromatin structure, DNA methylation (addition of a methyl group to the C5 position of cytosine, mainly at CpG dinucleotides), and metabolic-epigenetic crosstalk[8, 9]. These epigenetic changes can also persist, creating an innate immune memory that makes the macrophage more reactive to future stimuli (trained immunity). Research is identifying specific methylation profiles as early and predictive biomarkers for inflammatory pathologies. For instance, an "aberrant methylation" state has been identified in the macrophages of patients with coronary artery disease; this state favours the M1 pro-inflammatory phenotype over the M2, reflecting a systemic immunological imbalance[10].

Here, we investigated the temporal dynamics of chemically induced macrophage polarization by probing the biomechanical response of genomic DNA to nanoscale mechanical cues.

The core hypothesis behind this approach is that DNA methylation increases hydrophobic interactions and base stacking, thereby affecting molecular stiffness and overall conformation[11-13]. In this regard, the response of DNA to mechanical constraints imposed by nanostructured surfaces may provide the basis for an innovative diagnostic tool, shifting the focus from a traditional sequence-based analysis to physical properties of DNA[11]. We recently demonstrated the diagnostic potential of a Raman-based platform that exploits the interplay between mechanical and chemical interactions of target molecules with a disordered mat of silver-coated silicon nanowires (Ag/SiNWs)[14]. The distinct physico-mechanical conformations of genomic DNA extracted from healthy versus tumor cells, deposited via simple drop-casting onto the nanowire mat, enabled the reliable, rapid and label-free differentiation between healthy epithelial cells and melanoma samples[14, 15]. Significantly, this was achieved without the need for sophisticated and expensive biochemical or biomolecular DNA assays, while the disordered arrangement of the nanowires inherently relaxes the stringent reproducibility requirements typically associated with SERS substrates. The same approach was successfully applied to distinguish colon cancer subtypes with different aggressiveness[16], paving the way for the platform’s application in personalized medicine. Data analysis suggested that the differentiation is primarily related to the varying degrees of methylation between healthy and tumor molecules, and across tumor subtypes. Methylation status is expected to affect the conformational properties of the molecules during dispersion in solution and the subsequent drying process on the nanostructured substrates.

Here, we extended this approach to inflammation-induced macrophage activation, using the same nanostructured platform to capture the information inherent in the structural properties of DNA.

In particular, lipopolysaccharide (LPS) treatment was applied to monocyte-derived cells to generate the M1 phenotype. Genomic DNA was extracted from cell culture at different time points during the treatment and deposited onto the disordered matrix of nanowires. The thousands of point spectra coming from Raman mapping of the dried drop were used as a dataset for advanced multivariate statistical analysis aimed at classifying and identifying the samples under study. Data processing allowed the identification of key spectral components linked to vibrational signal alterations relevant for classification, which correlate with different physical interaction modes between the molecules and the substrate. The overall procedure allowed us to study in detail the time dynamics of M0 macrophage polarization towards M1 phenotype, following the trend of the evolving cell population during chemical activation, and to identify a candidate turning point at about 15 hours.

Our findings, complement the insights obtained with Raman-based approaches applied directly to cells[17-19], including the identification of a tipping point at about 14 h in LPS-stimulated RAW264.7 macrophages[19], and may contribute to advanced diagnostics; they could potentially be used to develop effective methodologies for modulating macrophage plasticity, and to the identification of therapeutic targets to reprogram the macrophage phenotype in vivo through targeted pharmacological interventions (“epidrugs”)[20, 21].

## Biological responsiveness

To verify the biological responsiveness of the cellular model used, PMA-differentiated U937 macrophages were exposed to LPS for 4, 8, 12, 16, 20 and 24 hours, using untreated M0 macrophages at time T0 as a reference condition. Treatment efficacy was assessed by RT-qPCR analysis of the pro-inflammatory markers TNF-α, IL6 and IL1B, together with morphological observations in phase-contrast. These standard biological parameters were analyzed to confirm the efficacy of LPS stimulation before evaluating the temporal response detected by the novel Raman-based platform. LPS-treated macrophages showed time-dependent transcriptional profiles for the three inflammatory markers studied (Fig. 1a-c). Specifically, TNF-α showed the earliest response, reaching its maximum mean expression level at 4 hours and progressively decreasing thereafter. IL6 also increased rapidly, reaching its highest mean level at 8 hours, followed by a gradual decline at later time points. IL1B, on the other hand, showed a later response, progressively increasing between 4 and 16 hours and remaining elevated for up to 24 h. The overall effect of time was statistically significant for all three inflammatory markers.

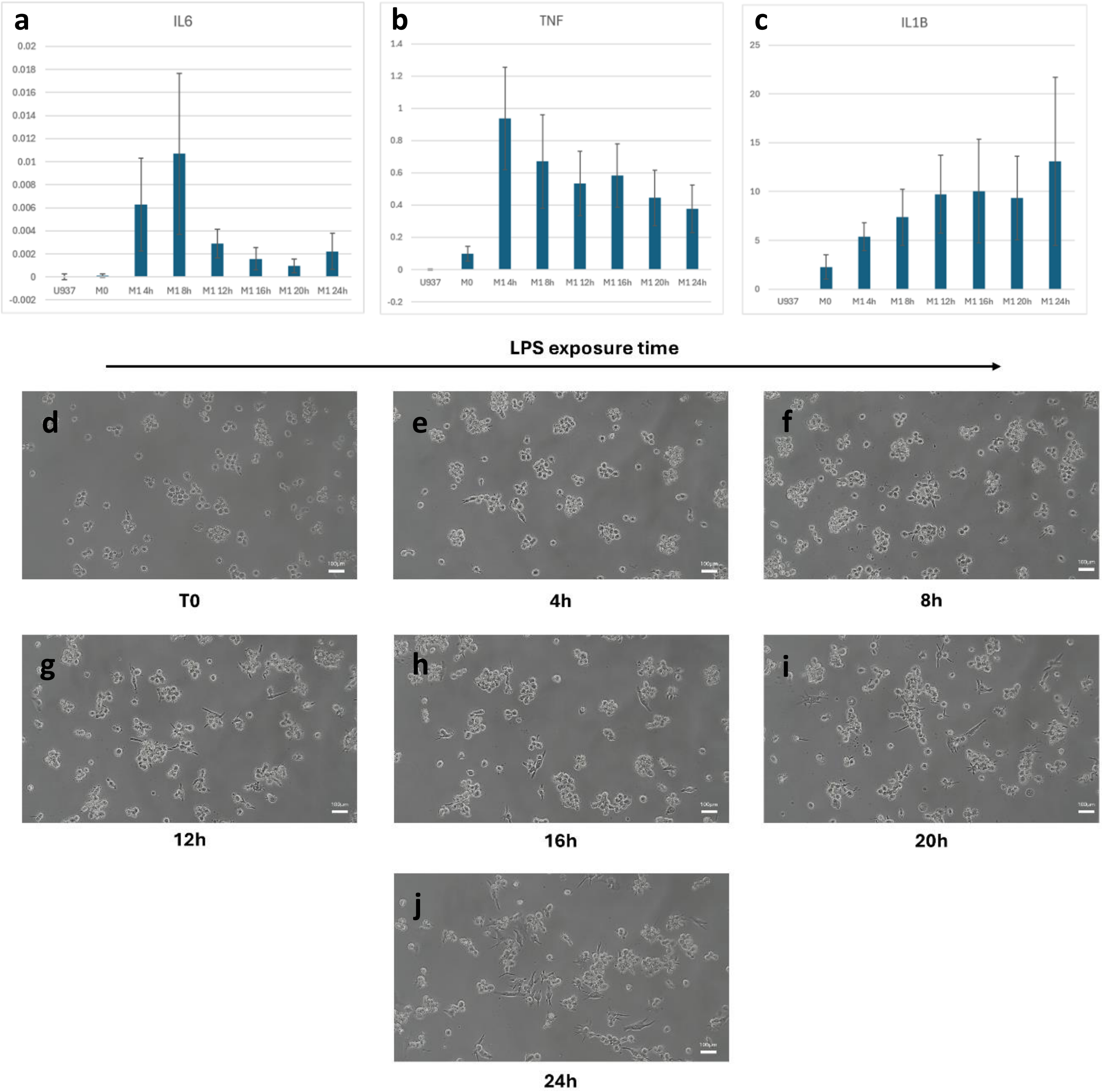

**Fig. 1**. **Biological responsiveness**. **a-c** Time-dependent transcriptional profiles of the three pro-inflammatory markers TNF-α, IL6 and IL1B in PMA-differentiated U937 macrophages following LPS exposure (4–24 hours). The overall effect of time was statistically significant for all three markers (Friedman test: TNF-α, $\chi^2(6) = 23.83$, $p = 0.00056$; IL6, $\chi^2(6) = 19.11$, $p = 0.00397$; IL1B, $\chi^2(6) = 25.54$, $p = 0.00027$; $n = 5$ independent experiments). **e-j** Phase-contrast microscopy images at different time exposure of PMA-differentiated U937 macrophages to LPS (4 to 24 hours). Untreated M0 macrophages at time T0 are reported as a reference condition (**d**). Scale bar = 100 μm.

These kinetics are consistent with the known temporal organization of macrophage activation into early, intermediate and late transcriptional programmes, as previously reported in PMA-differentiated U937 cells and transcriptomic studies[22-24]. Phase-contrast microscopy provided further evidence of LPS-induced cellular activation (Fig. 1e-j). At T0, M0 macrophages were predominantly rounded and organized in small clusters (Fig. 1d). During exposure to LPS, the cells progressively assumed more irregular, elongated or stellate profiles, accompanied by greater cellular flattening and the appearance of cytoplasmic extensions; these changes became more evident in the intermediate and late phases being particularly marked at 24 hours, in line with literature reports[25].

## Raman analysis

Subsequently, 5 μL of the aqueous solution of genomic DNA extracted from the cell culture at the different time points during the LPS treatment were deposited onto the disordered matrix of nanowires (Fig. 2a), and left to dry for about 30 minutes under controlled temperature and humidity laboratory conditions. Fig. 2b presents the optical image of one dried drop, showing the typical coffee-ring pattern at the outer edge of the droplet[26]. Raman maps were then acquired on the central region of the drops, exploiting the enhancement effect due to the formation of hotspots between neighboring Ag coated NWs upon laser irradiation, as already verified for the Ag/SiNWs platform[27]. The enhancement provided by the disordered arrangement of the NWs enables the sensitive detection of the target DNA molecules trapped within the hotspots, allowing the identification of their main spectral signatures at the working concentration of 20 ng/μL. Initially, the solutions corresponding to the phenotypic reference samples were measured. Fig. 2c presents the mean spectra calculated over the maps acquired on DNA extracted from a pure culture of monocytes, Macrophages M0 and Macrophages M1, together with that of the bare Ag/SiNWs (black line).

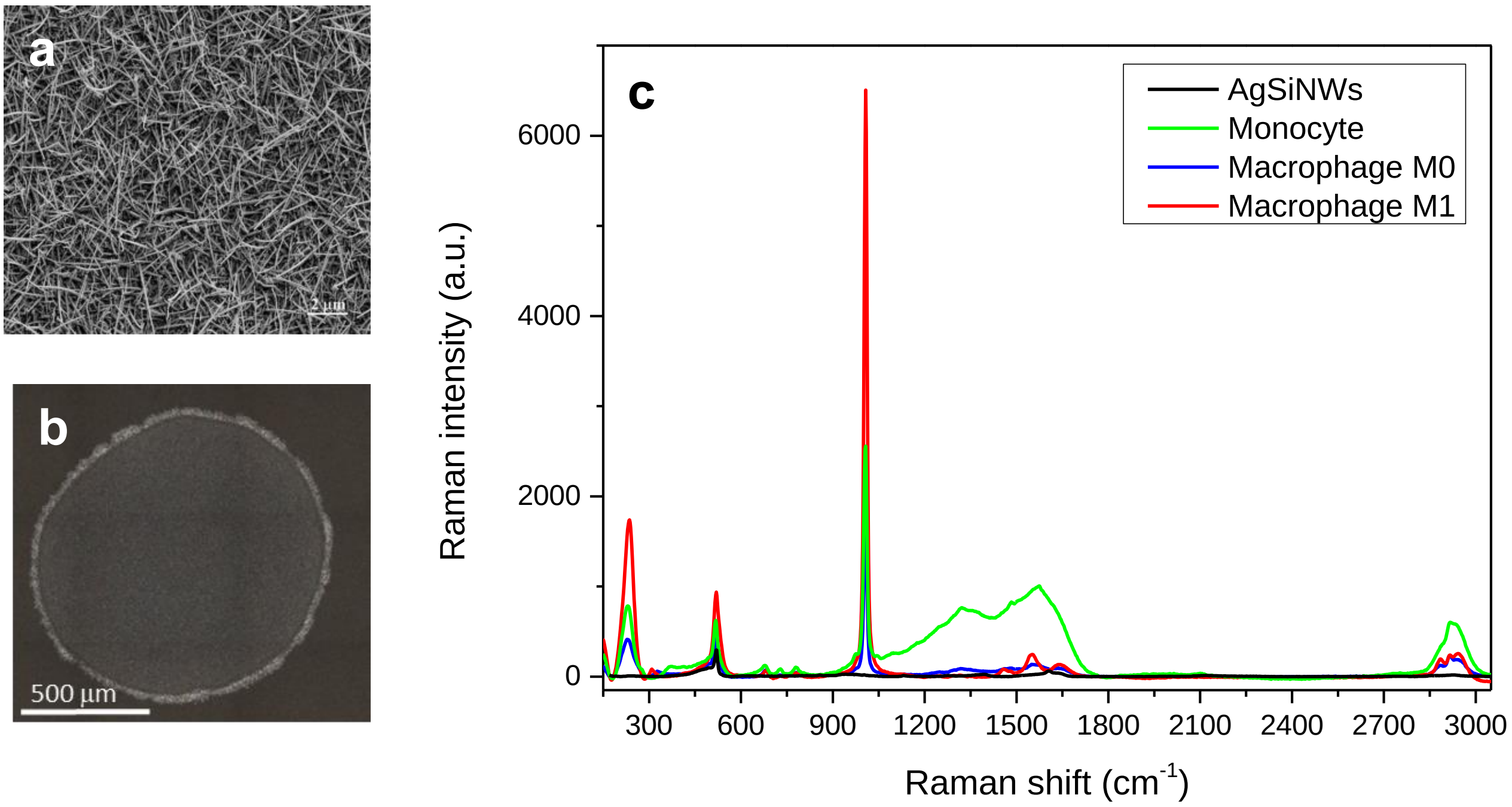

**Fig. 2**. **Raman mapping**. **a** Scanning Electron Microscopy (SEM) image of a dense mat of Ag coated SiNWs **b** Optical image of a drop of DNA aqueous solution deposited on the Ag/SiNWs and left to dry. **c** Mean Raman

spectra calculated over the entire maps collected on the reference samples: Bare Ag/SiNWs, DNA of monocytes, DNA of Macrophages M0, DNA of Macrophages M1.

The Raman data collected over the drops allow the identification of some specific bands due to the target DNA that are not present in the spectrum of pristine Ag/SiNWs, which is instead dominated by the Si peak at about 520 $cm^{-1}$. In particular, the bands between 600 and 800 $cm^{-1}$ are associated with aromatic in-plane bending vibrations of the bases, while those between 800 and 1200 $cm^{-1}$ are generally attributed to stretching vibrations of the phosphate moiety, though they appear overshadowed by the large contribution at 1000 $cm^{-1}$ due to phenylalanine as a spurious residue from the cell lysis process. Moreover, signs of carbonization induced by the laser beam are visible between 1200 and 1600 $cm^{-1}$, while the structured band at about 2934 $cm^{-1}$ corresponds to CH group vibrations. Finally, the intense peak at about 230 $cm^{-1}$, which is frequently reported for biological molecules containing nitrogen adsorbed on metallic nanostructures and ascribed to metal-nitrogen (Ag-N or Au-N) stretching vibration mode of the generated surface bond, indicates that the target DNA molecules interact with the Ag/SiNW surface through the N atoms of the base rings.

## Supervised classification of reference phenotypes

The thousands of spectra associated with the maps of monocytes, M0 and M1 represent the statistical reference frame for analysing thoroughly the samples obtained at different time points during the transition from M0 to M1. The discrimination of reference phenotypes was then evaluated using four supervised classification architectures: PCA-LDA, PCA-multinomial logistic regression, PCA-QDA and PLS-DA. Stratified 10-fold cross-validation yielded accuracies above 99.6% for all models, with selected latent dimensionalities differing across architectures (Extended Data Fig. 1). PCA-LDA and PCA-multinomial logistic regression achieved 99.79% accuracy, using 71 and 15 principal components, respectively. PLS-DA achieved 99.82% accuracy with 13 latent components, whereas PCA-QDA achieved 99.61% accuracy with 86 components. For PLS-DA, the selected model yielded a mean cross-validated RMSE of 0.1350 at 13 latent components.

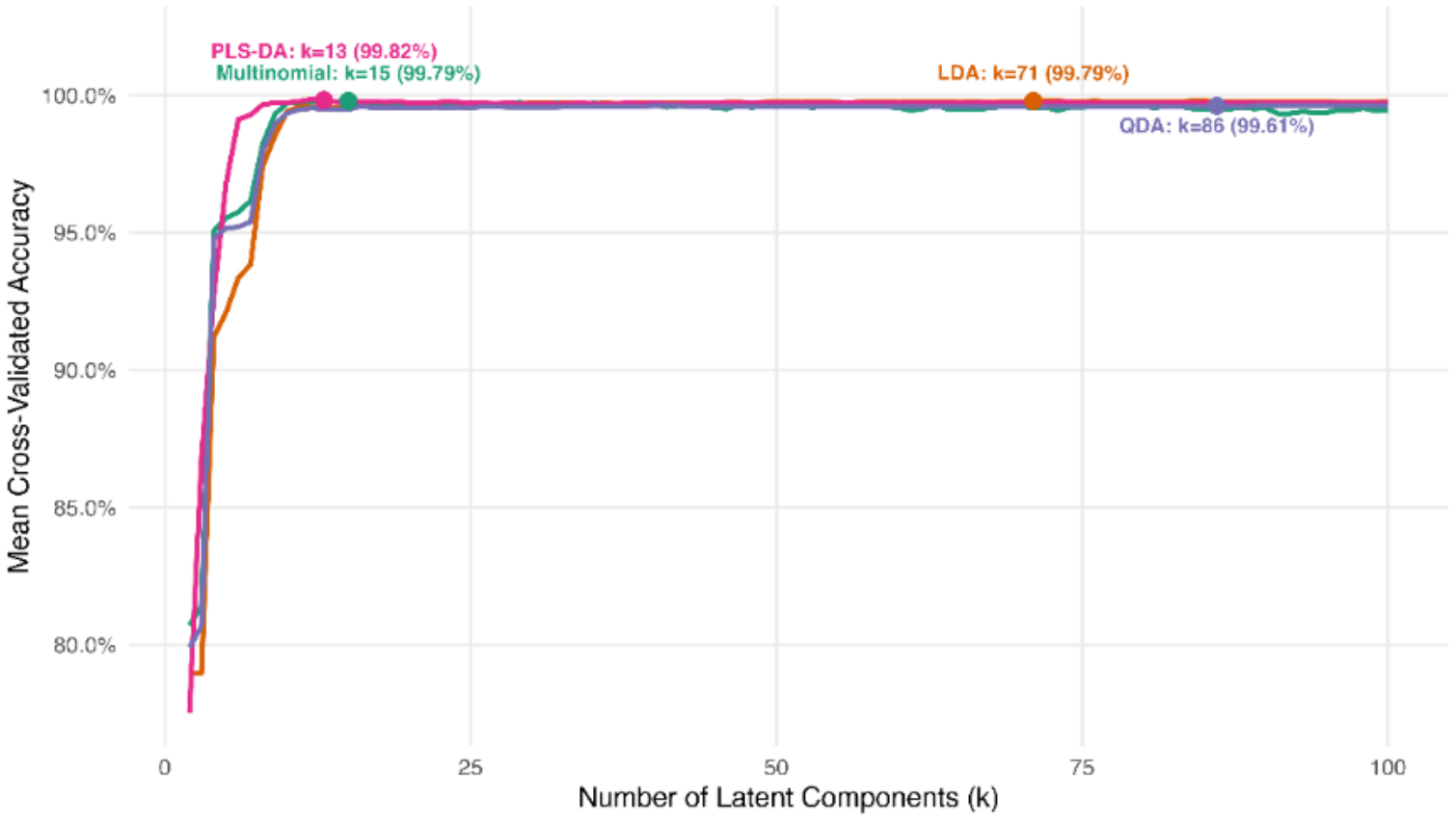

**Extended Data Fig. 1. 10-fold cross-validation accuracy across supervised models**. Dots highlight selected latent dimensionality k per architecture (all > 99.6% accuracy).

Because the Raman spectra were collected from maps of the same experimental drops, spectra from a given drop could be represented in both the training and validation folds. The cross-validation results therefore quantify classification performance at the spectral-observation level within the analysed dataset and should not be interpreted as independent validation on unseen drops or biological samples. Additionally, the M0 and M1 reference groups correspond to the $t = 0$ h and $t = 24$ h conditions of the LPS time course, respectively, and were therefore not independent of the temporal series boundary conditions. Nevertheless, the consistently high performance across classification architectures allowed the reference models to be used to investigate the relative temporal organization of the intermediate spectral observations.

## Macrophage Polarization dynamics

Afterwards, the temporal response during LPS treatment was visualized through the classification membership of spectra at intermediate time points. Fig. 3 reports the percentage attribution to the reference phenotypes of the spectra belonging to the maps collected on the DNA droplets derived from cells treated with LPS for increasing durations (from 4 to 20 hours). The data show a progressive shift of the spectral membership from the M0 reference, which predominated at 8–12 h in all classifiers, to the M1 reference, which predominated at 18–20 h; at 4 h the predominant membership was M0 or monocyte depending on the classifier. In the intermediate time intervals, the temporal profiles display fluctuations in the relative contributions of the monocyte-, M0- and M1-associated memberships. This behavior suggests that the transition could not be simply described as a monotonic replacement of one phenotype by another, reflecting the dynamic and asynchronous continuum of differentiation and polarization[28, 29]. Because DNA was extracted from many cells and deposited as a pooled solution, the membership fractions describe the spectral composition of each deposit and should not be read as the proportions of cells in each state.

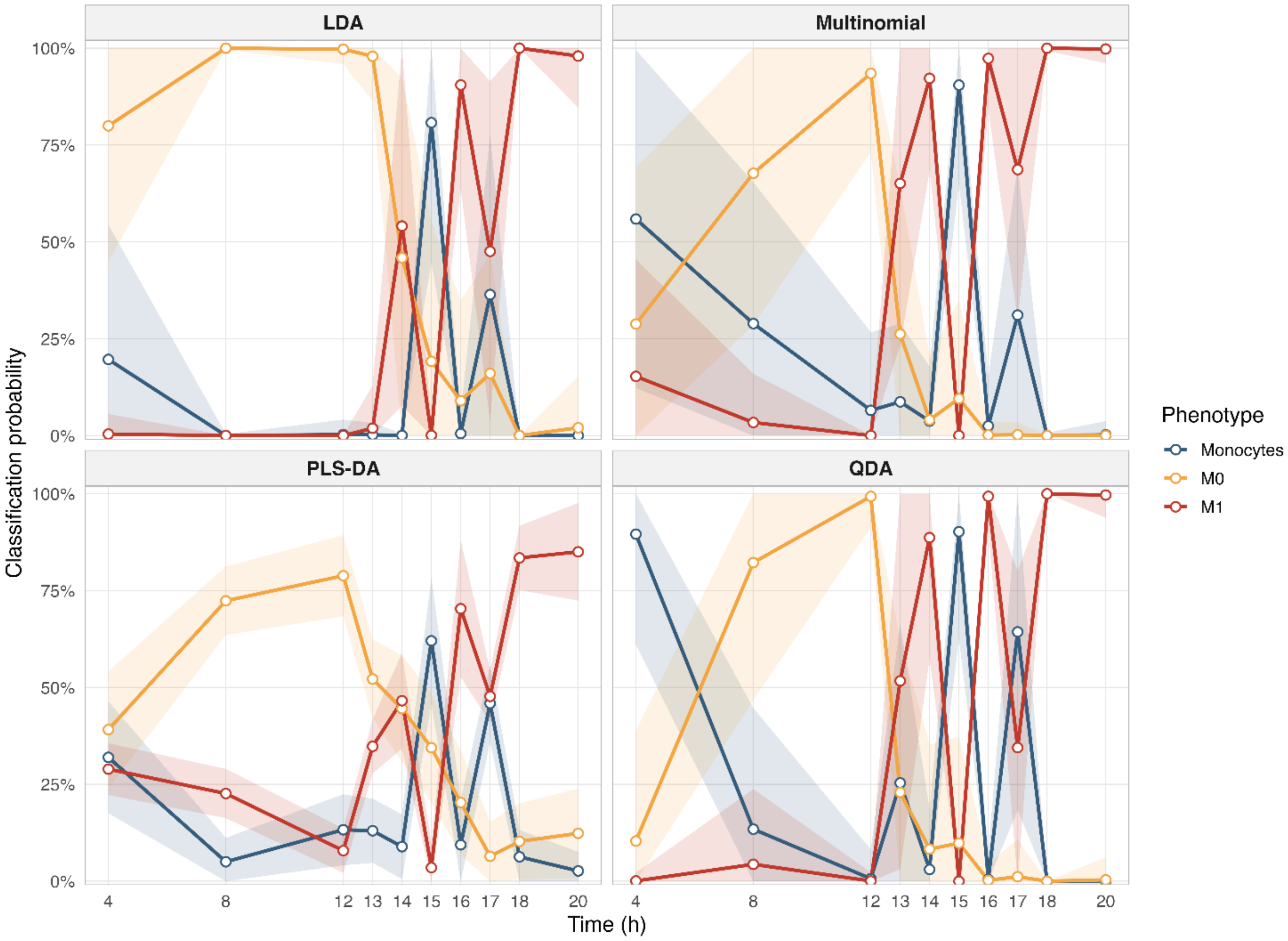

**Fig. 3 Macrophage differentiation dynamics during LPS treatment across classifiers**. The graphs report the percentage attribution to the reference phenotypes of the spectra belonging to the maps collected on the DNA droplets derived from cells treated with LPS for increasing durations, from 4 to 20 hours (mean class membership ± SD over experimental time: posterior probabilities for the PCA-based classifiers, normalized scores for PLS-DA; error bars are truncated to the 0–100% range).

To provide a common quantitative representation of phenotypic progression across classifiers, we defined supervised pseudotime as the difference between the M1 and monocyte membership scores for each spectrum. Negative pseudotime indicates a closer association with the monocyte reference, positive values indicate a closer association with M1, and values near zero correspond either to an intermediate position along the supervised axis or to predominant M0 membership. The resulting mean pseudotime trajectories showed an overall progression towards the M1-associated state, but with substantial fluctuations in the intermediate phase (Fig. 4).

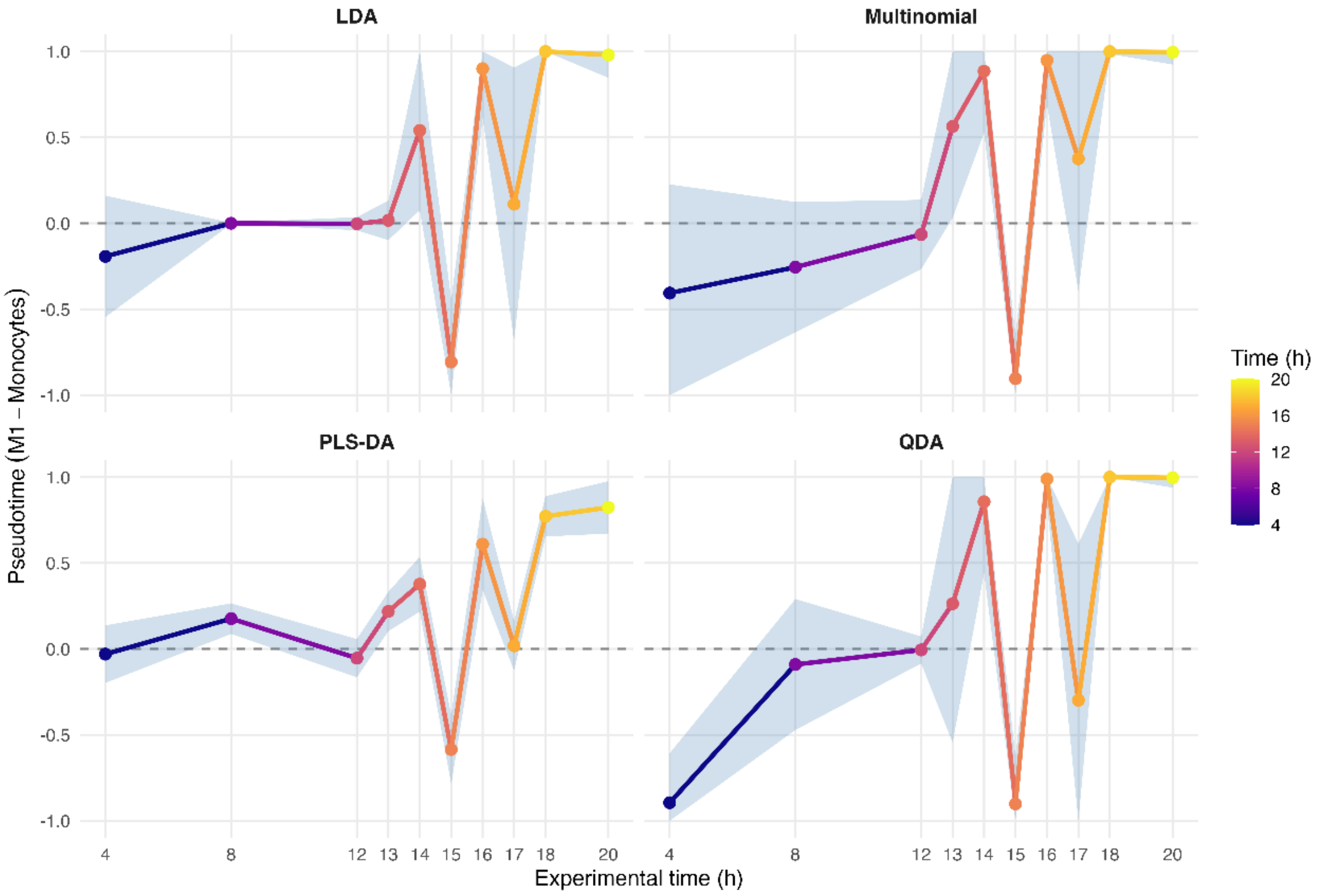

**Fig. 4 Supervised pseudotime trajectories across classifiers**. Mean $PT(t) = P(M1)-P(monocyte) \pm SD$ over experimental time; the band is truncated to the $[-1, 1]$ range.

At 4 h, mean pseudotime was negative for LDA, multinomial logistic regression, and QDA, while PLS-DA produced a value close to zero. At 8 and 12 h, mean pseudotime was close to zero in all models (from −0.26 to +0.18), reflecting the predominant M0 membership at these time points (Fig. 3). A shift towards the M1-associated region emerged at 13–14 h, although its magnitude differed across classifiers. At 14 h, mean pseudotime reached 0.541 for LDA, 0.885 for multinomial logistic regression, 0.377 for PLS-DA, and 0.857 for QDA. A marked reversal was observed at 15 h, when all four classifiers yielded negative mean pseudotime values (from −0.91 to −0.59), with predominant monocyte membership. This apparent and transient step backward towards the region associated with monocytes was followed by a clear progression in the positive direction at 16 h. Since a biological reversion of PMA-differentiated cells to the monocyte state is unlikely, this 15 h deflection may reflect an intermediate crucial phase of cellular reorganization captured by Raman spectroscopy, consistent with a non-linear process involving partially overlapping transcriptional, metabolic, epigenetic and phenotypic programmes[28, 29]. Pronounced oscillations of the mean pseudotime between 13 and 17 h, including a second decrease at 17 h in all classifiers, preceded strongly M1-associated values at 18 and 20 h across all classifiers, indicating that the intermediate transition phase is characterized by dynamic changes in the spectral phenotype rather than a smooth monotonic trajectory. The sign-flip test did not detect a significant directional asymmetry of the increments in any classifier (all $p > 0.58$), and the net-directionality index D ranged from 0.19 to 0.24, i.e. the net progression was less than one quarter of the total path length (Supplementary Table S2; Section S1.4). With only nine increments the test has limited power; these results are therefore descriptive and are consistent with, but do not by themselves demonstrate, oscillations preceding the final commitment towards the M1 phenotype.

Notably, this analysis indicates that monitoring the Raman signal alone can identify a candidate tipping point between the two phenotypes at around 15 h, in line with the tipping point at around 14 h reported for LPS-stimulated RAW264.7 macrophages by Raman spectroscopy applied to whole-cell analysis[19]. The temporal trajectory obtained by vibrational analysis differed from the early expression kinetics of pro-inflammatory transcripts. While TNF-α and IL6 reached peak mean expression within the first 4–8 h, the transition detected by Raman analysis became more pronounced at later time points, aligning qualitatively closer to the progressive morphological transformation of the cells. This temporal difference is biologically consistent given that RT-qPCR, Raman analysis and morphology observation investigate different levels of the activation process. While RT-qPCR detects the early initiation of cytokine transcription across successive gene-expression modules[23], macrophage activation requires the subsequent integration of transcriptional, epigenetic, metabolic, structural and cytoskeletal changes[30]. Consequently, the morphological manifestation and the Raman-detected conformation DNA changes occur at a later stage, reflecting the progressive consolidation of the activated M1-like phenotype rather than early gene expression.

To further assess whether the temporal patterns shown in Fig. 4 were robust to the choice of classifier, pairwise correlations were calculated between the model-specific mean pseudotime trajectories. Strong agreement was observed across models, with Spearman correlations ranging from 0.915 to 0.976 and Pearson correlations from 0.907 to 0.974 (Extended Data Table 1).

**Extended Data Table 1.** Spearman rank correlation $\rho$ and Pearson linear correlation r (in brackets) among the different models.

| Correlation | LDA | Multinomial | PLS-DA | QDA |
| --- | --- | --- | --- | --- |
| **LDA** | 1.0000 (1.0000) | 0.9758 (0.9312) | 0.9394 (0.9740) | 0.9152 (0.9299) |
| **Multinomial** | 0.9758 (0.9312) | 1.0000 (1.0000) | 0.9273 (0.9070) | 0.9636 (0.9330) |
| **PLS-DA** | 0.9394 (0.9740) | 0.9273 (0.9070) | 1.0000 (1.0000) | 0.9152 (0.9106) |
| **QDA** | 0.9152 (0.9299) | 0.9636 (0.9330) | 0.9152 (0.9106) | 1.0000 (1.0000) |

The strongest rank agreement was observed between LDA and multinomial logistic regression ($\rho = 0.976$), whereas the strongest linear agreement was found between LDA and PLS-DA ($r = 0.974$).

This concordance indicates that the classifiers recovered broadly similar temporal ordering and trajectory profiles, despite differences in the magnitude of their pseudotime estimates. Because all classifiers were trained on the same reference spectra and applied to the same time-series spectra, this concordance reflects robustness to the choice of classification architecture rather than an independent validation of the trajectory.

The temporal changes in mean pseudotime were accompanied by changes in spectral heterogeneity. The sample variance of pseudotime (dispersion of spectral observations along the supervised axis) differed across models and experimental time, with pronounced increases at selected intermediate stages (Fig. 5a-d). LDA variance peaked at 17 h (0.632), while multinomial logistic regression also showed its largest variance at 17 h (0.591). QDA displayed pronounced increases at 13 and 17 h (0.654 and 0.830, respectively). In contrast, PLS-DA yielded comparatively low variance throughout the time course, with its maximum at 16 h (0.071).

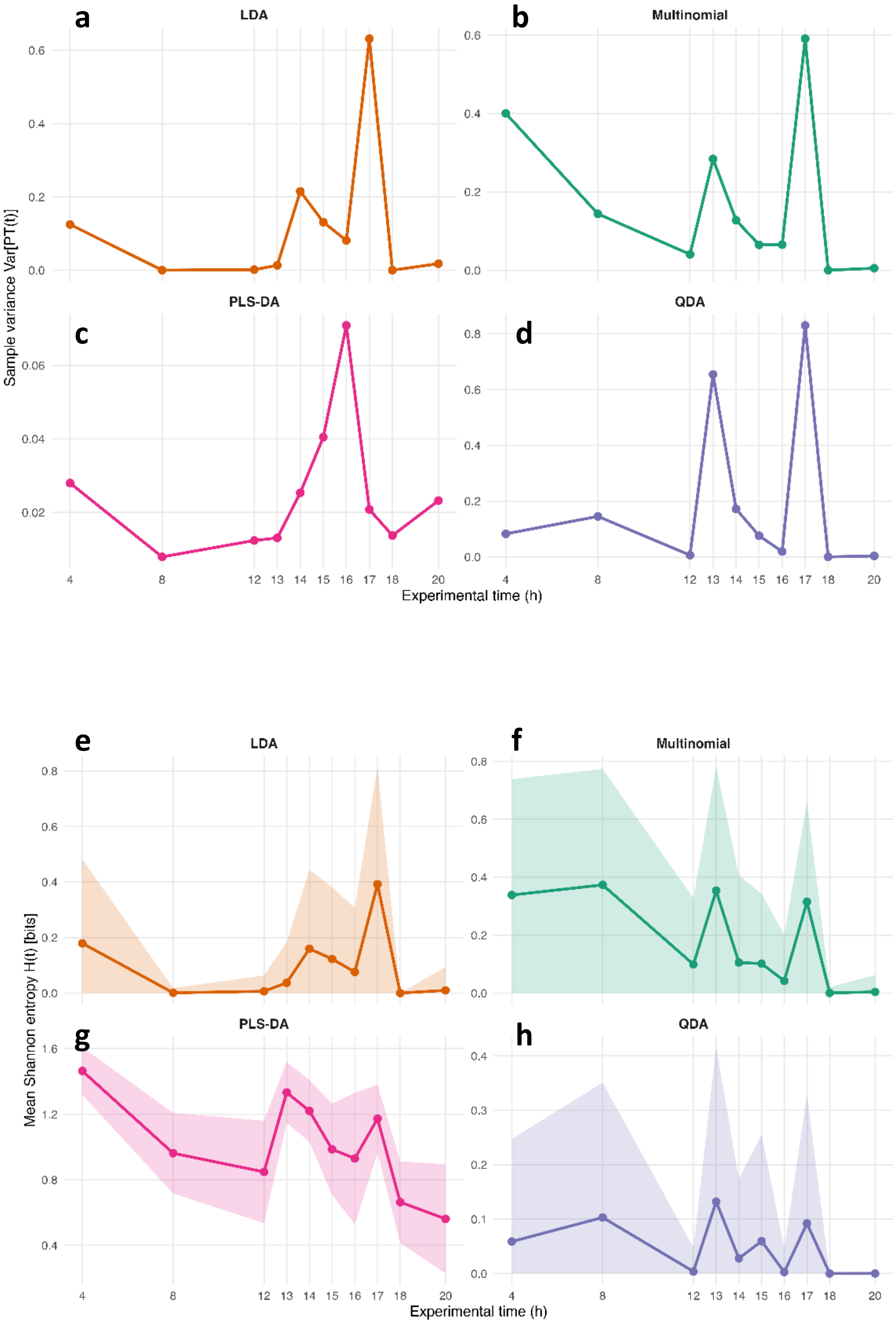

**Fig. 5 Spectral heterogeneity. a-d** Within-population pseudotime variance across classifiers. Increases in variance indicate higher spectral heterogeneity within the DNA deposit; y-axis scales differ between panels. **e-h** Mean Shannon entropy over time across classifiers. Mean entropy $H(t)$ (bits) ± SD at each time point; the band is truncated at 0 and y-axis scales differ between panels. Higher entropy indicates less decisive class membership

Shannon entropy provided a complementary measure of uncertainty in class membership (Fig. 5e-h). Entropy was consistently higher for PLS-DA than for the other classifiers, with mean values ranging from 0.561 to 1.464 bits across time points. The highest PLS-DA entropy was observed at 4 h (1.464 ± 0.146 bits), followed by elevated values during the intermediate phase. LDA, multinomial logistic regression and QDA generally yielded lower entropy, particularly at 18 and 20 h, where uncertainty approached zero. This pattern was consistent with the strong M1-associated membership observed at these late time points. Because these quantities were calculated across spectra within each experimental time point from a pooled cell population, the observed variance reflects both the biological diversity of the source cell population and the physical heterogeneity introduced by the deposition and drying process; it should not be interpreted as a direct measure of single-cell variability or independent biological-replicate variability.

## Discriminative spectral regions

Although classification reported in Fig. 3 is performed in reduced latent spaces, discriminative information can be mapped back to the original Raman wavenumbers through the PCA loadings or the PLS weights. This analysis shows that the most important contributions to phenotypic discrimination come from a limited number of Raman spectral regions rather than from diffuse global changes, consistently identified independently of the choice of classification architecture. In particular, three consensus Raman bands were identified, each supported by all four classifiers (Fig. 6). The strongest consensus region was centered at 1004.2 $cm^{-1}$ with a mean normalized importance of 0.698 (Fig. 6, B1). A second region was located at 2912.9 $cm^{-1}$, with a mean importance of 0.475 (Fig. 6, B2), while a third region centred at 248.4 $cm^{-1}$ showed a mean importance of 0.351 (Fig. 6, B3).

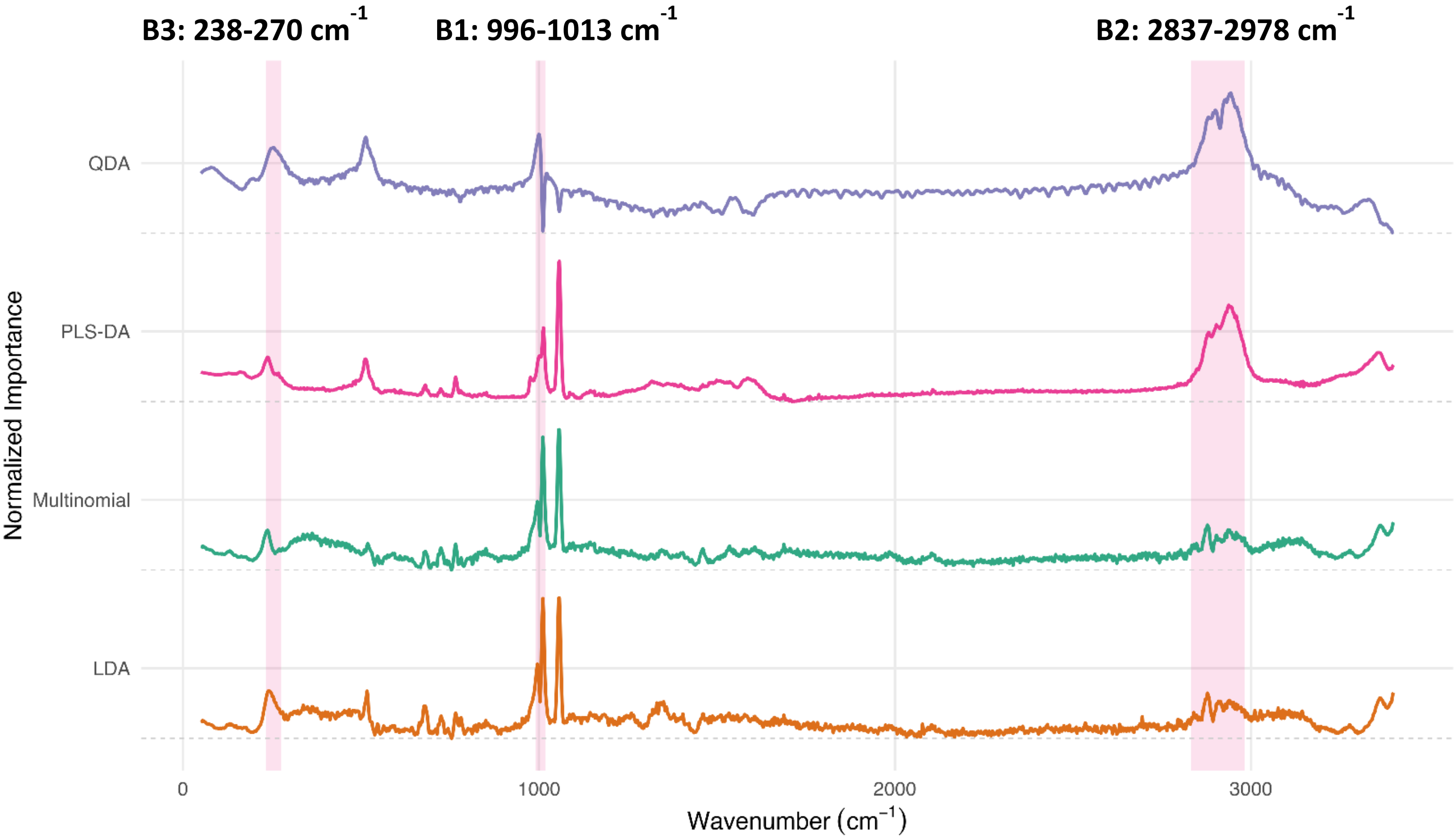

**Fig. 6 Consensus discriminative Raman bands across classifiers**. Profiles are offset vertically for clarity. Shaded regions highlight three consensus spectral regions: **B1**, spectral range 996-1013 $cm^{-1}$, centre at 1004.2 $cm^{-1}$, Mean normalized importance 0.698; **B2**, spectral range 2837-2978 $cm^{-1}$, centre at 2912.9 $cm^{-1}$, Mean normalized importance 0.475; **B3**, spectral range 238-270 $cm^{-1}$, centre at 248.4 $cm^{-1}$, Mean normalized importance 0.351;

The band around 1004 $cm^{-1}$ is strongly influenced by the phenylalanine-related contribution, and it is therefore attributed to residual protein material and possibly to residual reagents from the extraction procedure, and not interpreted as a specific DNA-associated biomarker. Differently, the region around 2913 $cm^{-1}$ is ascribed to CH-related vibrations, and represents a spectral feature of interest in the context of DNA changes during LPS treatment. We hypothesize that its contribution to phenotypic discrimination partly arises from differential DNA methylation profiles between monocytes, M0 and M1 macrophages, which can modulate molecular biomechanics, although contributions from other CH-containing species cannot be excluded. Specifically, methylation can alter hydrophobic interactions and base stacking, with possible variations in molecular stiffness and conformation; this may in turn affect DNA arrangement both in solution and during droplet evaporation on the nanostructured surface. Similarly, the low-wavenumber band around 248 $cm^{-1}$ is expected to depend on the density of coordinate bonds between the nitrogen atoms of the bases and the metallized nanowire surface, which may be influenced by the degree of DNA coiling; a contribution of Ag–Cl vibrations, which also occur in this region, cannot be excluded. Moreover, two other peaks appear significant for some classifiers: the one at 520 $cm^{-1}$, attributed to the silicon substrate, and the sharp one at approximately 1045 $cm^{-1}$, associated with nitrate ions characteristic of silver coated surfaces. The weight of both spectral features depends on the spatial uniformity of the DNA distribution at the center of the droplet, and therefore, at least in part, on the degree of aggregation of the target molecules. These assignments are consistent with the physical sensitivity of the platform to DNA–substrate interactions, although the importance profiles alone do not establish unique biochemical origins for the individual bands. Differently, the signs of laser-induced carbonization which are visible between 1200 and 1600 $cm^{-1}$ as broad, non-specific features, differ in nature from the sharp vibrational modes of DNA and of the DNA–substrate interaction, and lie outside the regions identified as most informative by all four classifiers, indicating that the discrimination between phenotypes is not driven by the carbonization contribution.

# Conclusions

In this study, by combining SERS measurements on disordered Ag-coated silicon nanowire substrates with complementary statistical and machine-learning approaches, we classified genomic DNA from distinct macrophage phenotypes with high spectrum-level accuracy and tracked the temporal dynamics of M0-to-M1 polarization. By probing physical properties of DNA that we hypothesize to be linked to upstream epigenetic modifications, our platform captured the non-monotonic transition of the cell population during chemical stimulation, identifying a candidate turning point at approximately 15 h. These findings could inform new strategies to modulate macrophage plasticity and control the progression of inflammatory processes [20, 21].

Unlike emerging methodologies such as Loop-seq[31], which probe DNA flexibility through enzymatic processing and sequencing-based readouts, this optical platform directly senses DNA conformational properties and distinct molecule–nanostructure physical interactions, without requiring complex biochemical workflows or surface functionalization. A central strength of this work lies in the synergy between the vibrational information encoded in genomic DNA and the analytical framework designed to decode it. The convergence of four distinct classification architectures, differing in covariance assumptions, decision boundaries, and latent-variable extraction, onto a consistent trajectory provides robustness to the choice of classifier beyond single-model analyses. Furthermore, integrating reference-anchored pseudotime, within-population variance, Shannon entropy, and consensus wavenumber importance provides an interpretable set of descriptors of cell-state transitions at both the population and single-spectrum levels. Although demonstrated here on macrophage polarization, this framework is readily adaptable to other cellular systems and spectroscopic datasets, provided suitable reference states are available.

These results should be regarded as a proof of concept. Classification performance was assessed at the level of individual spectra within the available reference maps, and the link between spectral changes and DNA methylation was inferred rather than measured. Confirmation of the turning point in independent time courses, validation on independent biological samples and direct measurements of DNA methylation will be required to establish the biological significance of the observed spectral dynamics.

Looking forward, these findings support exploring DNA biomechanics as a source of structural, and potentially epigenetic, biomarkers for minimally invasive diagnostics via liquid biopsy. Detecting biomechanical alterations directly in circulating cell-free DNA (cfDNA) could support the early identification of chronic inflammatory states, tumor-associated macrophages (TAMs), which orchestrate cancer-related inflammation[32, 33], and autoimmune conditions. Additionally, if the spectral signatures can be related to helix rigidity and torsion, the approach could help assess target engagement for DNA-interacting drugs, such as intercalating chemotherapeutics.

More broadly, by shifting from conventional biochemical profiling to the optical probing of biomechanical traits, this spectroscopic-statistical approach provides a versatile framework for studying other clinically and biologically relevant molecular systems, such as protein misfolding and aggregation in neurodegenerative diseases[34].

# Materials and Experimental Methods

## U937 Cell Culture and Macrophage Differentiation

The human monocytic cell line U937 was obtained from the American Type Culture Collection (CRL-1593.2, ATCC, Rockville, MD, USA). Cells were cultured in high glucose RPMI-1640 Medium (S.I.A.L. S.r.l., Rome, Italy), supplemented with 10% heat inactivated fetal bovine serum (FBS; S.I.A.L. S.r.l.), 2mM L-glutamine (Sigma-Aldrich, Darmstadt, Germany) and 100 U/ml penicillin and 100 µg/ml streptomycin (S.I.A.L. S.r.l.). Cells were maintained at 37 °C in a humidified atmosphere containing 5% $CO_2$ and routinely subcultured according to cell density.

For macrophage differentiation, U937 cells (passages 5-10) were seeded in 6-well culture plates at a density of $5 \times 10^5$ cells per well and treated with phorbol 12-myristate 13-acetate (PMA; Sigma-Aldrich, Darmstadt, Germany) at a final concentration of 10 ng/ml. After 24 hours of PMA exposure, the culture medium was removed, and cells were washed with phosphate-buffered saline (PBS). PMA-differentiated adherent cells were considered M0-like macrophages.

## LPS Stimulation and Time-Course Experimental Design

Following 24 h of PMA-induced differentiation, M0-like macrophages were immediately stimulated with lipopolysaccharide (LPS) from Escherichia coli O111:B4 (Sigma-Aldrich, Darmstadt, Germany) at a final concentration of 100 ng/mL to induce a pro-inflammatory M1-like phenotype.

Cells were collected at 4, 8, 12, 16, 20, and 24 h after LPS administration to investigate the temporal progression of macrophage activation. M0-like macrophages collected after 24 h of PMA-induced differentiation and prior to LPS stimulation were used as the baseline macrophage condition, while undifferentiated U937 cells were included as the monocytic reference condition. At the indicated time points, samples were detached by trypsinization, collected and processed for genomic DNA extraction and for RNA extraction and subsequent quantitative real-time PCR analysis, which was performed as a biological validation of the successful induction and temporal progression of the LPS-driven pro-inflammatory macrophage phenotype.

## Total RNA Extraction and Quantification

Total RNA was extracted from U937 monocytes, PMA-differentiated M0-like macrophages, and LPS-stimulated M1-like macrophages using the Total RNA Purification Kit (Norgen Biotek Corp., Thorold, ON, Canada), according to the manufacturer's instructions. Briefly, cell samples were lysed in Buffer RL and clarified by centrifugation to remove cellular debris. An equal volume of 70% ethanol was added to the lysates, which were subsequently loaded onto the provided spin columns for RNA binding. Residual genomic DNA was removed by on-column DNase digestion using the RNase-Free DNase I Kit (Norgen Biotek Corp.), followed by the recommended washing steps. Total RNA was subsequently eluted in Elution Solution A and stored at −70 °C until qRT-PCR analysis.

RNA concentration was determined using a NanoDrop™ Ultra Microvolume Spectrophotometer (Thermo Fisher Scientific, Waltham, MA, USA). A260/A280 absorbance ratios ranging from 1.9 to 2.1 were considered indicative of high RNA purity. Purified RNA was subsequently used for complementary DNA (cDNA) synthesis.

## Reverse Transcription and Quantitative Real-Time PCR Analysis

First-strand cDNA was synthesized from 0.5 µg of total RNA using random primers and the yourSIAL® cDNA Synthesis Kit (S.I.A.L. S.r.l., Rome, Italy), according to the manufacturer's instructions.

Gene expression was assessed by quantitative real-time PCR (qRT-PCR) using SsoAdvanced™ Universal SYBR® Green Supermix (Bio-Rad, Hercules, CA, USA) on a CFX ConnectTM Real-Time PCR System (Bio-Rad, Hercules, CA, USA). The expression of the pro-inflammatory markers IL6,

TNF-α, and IL1B was evaluated, using GAPDH and Ribosomal Protein L34 (RPL34) as the reference gene for normalization.

Reactions were performed in technical triplicate in a final volume of 20 µL, containing 0.5 µL of cDNA template and gene-specific primers at a final concentration of 250 nM. Primer sequences and corresponding annealing temperatures are reported in Table 1.

Amplification was performed under the following cycling conditions: 50 °C for 2 min, 95 °C for 10 min, followed by 40 cycles at 95 °C for 15 s and 60 °C for 1 min. Melting-curve analysis was performed at the end of the amplification protocol to assess amplicon specificity. Negative controls were included to exclude contamination and nonspecific amplification.

Relative gene expression was normalized to Glyceraldehyde-3-Phosphate Dehydrogenase (GAPDH). Normalized transcript levels were calculated according to the $2^{-}\Delta\mathrm{Ct}$ method:

$$\Delta\mathrm{Ct} = \mathrm{Ct_t Target} - \mathrm{Ct_G GAPDH}$$

For analyses expressing gene expression relative to the M0-like macrophage condition, fold changes were calculated using the $2^{-}\Delta\mathrm{Ct}$ method, with M0-like macrophages used as the calibrator.

**Extended Data Table 2**. Primer sequences used for qRT-PCR

| Target Gene | Primer | Sequence (5′–3′) | Annealing Temperature (°C) |
| --- | --- | --- | --- |
| IL6 | Forward | 5′-agtacctccagaacagatttg -3′ | 60 |
| | Reverse | 5′-gggtggttattgcatctagat -3′ | |
| TNF-α | Forward | 5′-tccccagggacctctctcta-3′ | 60 |
| | Reverse | 5′-cttgtcactcggggttcgag-3′ | |
| IL1B | Forward | 5′-agccatggcagaagtacctg-3′ | 60 |
| | Reverse | 5′-gggccatcagcttcaaagaac-3′ | |
| GAPDH | Forward | 5′-catcatctctgccccctct-3′ | 60 |
| | Reverse | 5′-caaagttgtcatggatgacct-3′ | |
| RPL6 | Forward | 5′-gaaacatgtcagcagggcc-3′ | 60 |
| | Reverse | 5′-tgactctgtgcttgtgcctt3? | |

## Genomic DNA Extraction and Quantification

For downstream Raman mapping and biomechanical analysis, a higher temporal resolution was adopted for genomic DNA sampling than for the qRT-PCR time-course. While gene expression analysis was primarily performed to biologically validate the LPS-induced pro-inflammatory activation, DNA sampling was designed to more closely resolve the temporal evolution of molecular changes associated with the phenotypic transition.

Genomic DNA was therefore collected from U937 monocytes, PMA-differentiated M0-like macrophages before LPS stimulation, and LPS-stimulated M1-like macrophages at 4, 8, 12, 13, 14, 15, 16, 17, 18, 20, and 24 h after stimulation. The sampling frequency was increased between 12 and 18 h to achieve a higher temporal resolution during the intermediate phase of the LPS-induced phenotypic transition.

Genomic DNA was extracted using the DNeasy Blood & Tissue Kit (QIAGEN GmbH, Hilden, Germany), according to the manufacturer's instructions, including the RNase A treatment to remove residual RNA and minimize its potential contribution to the Raman spectra. Briefly, cell pellets were resuspended in PBS and lysed in the presence of Proteinase K and Buffer AL. Samples were incubated at 56 °C for 10 min to promote protein digestion and cell lysis. Absolute ethanol was subsequently added to the lysates, which were loaded onto DNeasy Mini spin columns for DNA binding. Columns were sequentially washed with Buffers AW1 and AW2, and purified genomic DNA was subsequently eluted in in nuclease-free water a final volume of 100 µl.

DNA concentration and purity were assessed using a NanoDrop™ Ultra Microvolume Spectrophotometer (Thermo Fisher Scientific, Waltham, MA, USA). Absorbance at 260 nm was used for DNA quantification., Both A260/A280 and A260/A230 absorbance ratios were determined for each sample to assess potential contamination by residual proteins and other extraction-related contaminants. A260/A280 ratios of approximately 1.8 and A260/A230 ratios ranging from 2.0 to 2.2 were considered indicative of high DNA purity. Prior to Raman analysis, all genomic DNA samples were normalized to 20 ng/µL, a concentration previously identified as optimal to minimize concentration-dependent effects while ensuring appropriate DNA density and deposition onto the nanowire-based substrate. For each measurement, a 5 µL droplet, corresponding to 100 ng of genomic DNA, was deposited onto the nanostructured substrate and subsequently subjected to Raman analysis.

## Substrate fabrication and characterization

Mats of SiNWs were fabricated on silicon via Plasma Enhanced Chemical Vapor Deposition (PECVD). In particular, SiNW growth was catalyzed by a 2 nm thick Au film, using $SiH_4$ and $H_2$ as precursor gases. The resulting SiNW structures were successively covered with a 100 nm thick Ag film by thermal evaporation, yielding the final Ag/SiNW SERS platform, consisting of a mat of randomly oriented, in-plane arranged nanowires. The nanowires were approximately 2-3 μm long with an average diameter of 70-80 nm at the base (Fig. 1a). Further details on the fabrication processes, morphological characterization and SERS efficiency are reported in refs. 14 and 27.

## Raman analysis

5 µL of each DNA solution was micropipetted onto the nanostructured substrate. After drying, Raman maps of 2000-3000 spectra each were acquired using a Thermo Fisher Scientific DXR2xi Raman Microscope, with excitation at 532 nm, low laser power (2 mW at the sample surface) and a 50× objective (NA 0.75) to limit sample degradation, with each point spectrum consisting of 20 accumulations, 0.05 s each. Maps were collected in the central region of the dried droplet with a fixed spatial step of 4 μm to avoid overlap between adjacent sampling points. Spectra were recorded by using a Full Range grating with a spectral resolution of about 5 cm, over the 50–3400 $cm^{-1}$ range (1738 data points per spectrum). Cosmic ray removal and fluorescence background subtraction were automatically performed using the instrument’s acquisition software, while no baseline correction or intensity normalization was applied to the exported spectra before statistical analysis; the number of spectra analysed for each condition is reported in Supplementary Table S1.

# Statistical Methods and Data Analysis

## Reference based spectral classification

All statistical analyses were performed in R (version 4.4.1) with the packages caret, MASS, nnet and pls. To characterize macrophage activation dynamics from Raman spectra, we developed a reference-based supervised statistical framework in which spectra from monocytes, M0 macrophages (0 h) and M1 macrophages (24 h) were used to define the phenotypic reference states. Four classification models were considered (Extended Data Table 3): principal component analysis (PCA) followed by linear discriminant analysis (PCA-LDA), PCA followed by multinomial logistic regression, PCA followed by quadratic discriminant analysis (PCA-QDA), and partial least squares discriminant analysis (PLS-DA)[35, 36]. This combination allowed us to assess the temporal evolution of the spectral phenotype using different statistical approaches and to evaluate the robustness of the resulting patterns across models.

Before model fitting, spectral data were standardized (each wavenumber centred and scaled to unit variance, with parameters estimated on the training spectra only and then applied to the held-out or projected spectra) to account for differences in scale across wavenumbers. For the PCA-based classifiers, principal component analysis was used to reduce the dimensionality of the spectral data while retaining the dominant sources of spectral variation. The resulting principal component scores were then used as inputs to the classification models. Linear discriminant analysis identifies class separation through linear decision boundaries, whereas multinomial logistic regression estimates class membership through a model of the relative class probabilities. Quadratic discriminant analysis allows class-specific covariance structures and therefore more flexible, nonlinear decision boundaries. In contrast, PLS-DA directly relates spectral variation to the reference class labels through latent components optimized to capture response-related information [36]. The four approaches were trained exclusively on the reference spectra, with model complexity selected independently for each classifier.

## Model selection and temporal projection

Model complexity was optimized using stratified 10-fold cross-validation, in which the reference spectra were divided into ten subsets while preserving class proportions. Models were repeatedly fitted on nine subsets and evaluated on the remaining subset. For PCA-LDA, PCA-multinomial logistic regression and PCA-QDA, the number of retained principal components was selected by maximizing mean cross-validation classification accuracy (ties resolved in favour of the smallest number of components). For PLS-DA, the number of latent components was instead selected by minimizing the mean cross-validation root mean squared error between the predicted and one-hot encoded class responses. The selected models were subsequently refitted using all reference spectra. The cross-validation procedure was performed at the spectrum level and was therefore intended to assess model selection within the available reference data, rather than generalization to independent biological replicates.

**Extended Data Table 3**. Overview of the four supervised classification approaches used to characterize macrophage activation from Raman spectra.

| Classifier | Dimensional Reduction | Decision Boundary & Distributional Assumption | Covariance/Regularization Structure | Model Tuning Criterion (10-fold CV) |
| --- | --- | --- | --- | --- |
| **PCA-LDA** | Unsupervised PCA ($z_i \in \mathbb{R}^k$) | Linear; multivariate Gaussian | Pooled within-class covariance $\Sigma$ | Max classification accuracy |
| **PCA-Multinomial** | Unsupervised PCA ($z_i \in \mathbb{R}^k$) | Log-linear; discriminative (distribution-free) | Maximum likelihood | Max classification accuracy |
| **PCA-QDA** | Unsupervised PCA ($z_i \in \mathbb{R}^k$) | Quadratic; multivariate Gaussian | Class-specific covariances $\Sigma_c$ | Max classification accuracy |
| **PLS-DA** | Supervised PLS latent variables | Linear projection onto response $Y$ | Covariance maximization between $X$ and $Y$ | Min cross-validated RMSE |

The trained reference models were then applied to Raman spectra of DNA from monocyte-derived cells acquired at intermediate time points following LPS stimulation. Importantly, these intermediate spectra were projected onto the previously established reference models without retraining or modifying the model parameters. Each spectrum was thereby assigned a set of class membership values representing its relative correspondence to the monocyte, M0 and M1 reference phenotypes.

For the probabilistic classifiers, these values correspond to estimated class probabilities, whereas PLS-DA provides normalized class membership scores. Keeping the reference models fixed ensured that temporal changes were evaluated within a common phenotypic coordinate system rather than reflecting changes in the classification model itself.

It should be noted that the probabilistic classifiers (PCA-LDA, PCA-multinomial logistic regression and PCA-QDA) produce posterior class probabilities derived from parametric distributional assumptions, which tend to yield probabilities close to 0 or 1 for observations far from the decision boundaries, i.e. sharp, low-entropy assignments for clearly classified observations. PLS-DA, by contrast, produces continuous regression scores that are non-negative constrained and renormalized to sum to unity, a procedure that generally results in softer membership distributions and correspondingly higher Shannon entropy values, particularly when observations fall at intermediate positions along the phenotypic axis. Entropy values across classifiers should therefore be interpreted in relative rather than absolute terms, as they reflect both the phenotypic position of the observations and the inherent sharpness of each classifier's probability assignment mechanism.

## Quantification of macrophage activation dynamics

To characterize macrophage activation over time, the difference between M1 and monocyte class-membership values was used to define a continuous score for each spectrum, which we refer to as supervised pseudotime by analogy with the pseudotemporal ordering of single cells[37]. This score provides a measure of relative positioning along the reference phenotypic axis, with negative values indicating greater monocyte membership, positive values indicating greater M1 membership, and values close to zero indicating either similar membership to the two reference phenotypes or predominant membership to the M0 reference, which does not enter the score. The mean pseudotime at each experimental time point was used to describe the temporal trajectory of macrophage activation.

Although M0 represents the actual starting condition of the LPS-induced polarization process, monocytes were retained as the low-reference anchor of the pseudotime axis for two reasons. First, the three-class classifier requires all three reference states to define the full spectral simplex from which class memberships are estimated. Second, retaining monocytes as an anchor allows the pseudotime score to capture potential monocyte-like residual states in the transitional population, which may arise from incomplete PMA-induced differentiation at the individual cell level. With the alternative definition $PT = P(M1) - P(M0)$, computed from the same class memberships (Fig. 3), the decrease at 15 h and the recovery at 16 h are preserved for all four classifiers, with smaller amplitude (mean values from −0.31 to −0.10 at 15 h), whereas the early time points, particularly 8–12 h, shift towards the M0 end of the axis.

The consistency of the inferred temporal trajectories across the four classifiers was evaluated by calculating pairwise Pearson and Spearman correlation coefficients between their mean pseudotime trajectories. Pearson correlation assessed agreement in the overall linear profile, whereas Spearman correlation evaluated concordance in temporal ordering. This comparison allowed us to determine whether the observed temporal patterns were robust to the choice of classification method.

Temporal directionality was assessed from the pseudotime increments between consecutive experimental time points. Their mean, cumulative net change, and a normalized net-directionality index were used to summarize overall progression along the monocyte–M1 reference axis. A Monte Carlo sign-flip test[38] was used to evaluate directional asymmetry; full definitions and numerical results are provided in Section S1.4 and Table S2 of the Supplementary Methods.

Moreover, spectral heterogeneity and classification uncertainty were characterized using pseudotime variance and Shannon entropy, respectively. Pseudotime variance quantified the dispersion of spectra along the phenotypic axis at each time point, whereas entropy measured the uncertainty associated with the class-membership distribution of individual spectra. Mean entropy and its standard deviation were calculated for each time point and classifier. These complementary metrics provide a description of temporal progression, inter-model consistency, directional changes and spectrum-level heterogeneity (Extended Data Table 4). The mathematical definitions and computational details of all metrics are provided in Supplementary Section S1.4.

**Extended Data Table 4**. Summary of the statistical metrics used to characterize macrophage activation dynamics, including phenotypic progression along the supervised pseudotime axis, concordance between classification models, temporal directionality, and spectrum-level heterogeneity and classification uncertainty.

| Aspect | Evaluation | What it characterizes |
| --- | --- | --- |
| **Phenotypic progression (pseudotime)** | Mean pseudotime at each experimental time point, derived from the M1–monocyte membership difference | Temporal evolution along the reference phenotypic axis |
| **Inter-model trajectory concordance** | Pairwise Pearson and Spearman correlations between model-specific mean pseudotime trajectories | Consistency of the inferred temporal dynamics across classifiers |
| **Temporal directionality** | Consecutive mean-pseudotime increments; mean increment, total net increment, normalized net-directionality index and number of positive increments | Direction, magnitude and overall balance of temporal progression |
| **Spectral heterogeneity and classification uncertainty** | Sample variance of pseudotime across spectra; mean Shannon | Dispersion along the phenotypic axis and |
| | entropy and SD of entropy at each time point | uncertainty in class membership |

## Identification of discriminative spectral regions

Finally, spectral regions associated with phenotype discrimination were identified through model-specific wavenumber importance profiles. Importance was derived from the PCA-based classifiers using their respective discriminative coefficients or class-separation information, and from variable importance in projection (VIP) scores for PLS-DA[39]. Each importance profile was independently normalized to facilitate comparison of its relative spectral structure across models. Candidate peaks were identified as local maxima exceeding the 90th percentile of the normalized importance profile, subject to a minimum separation of 15 $cm^{-1}$. Peaks detected across the four classifiers were subsequently grouped into consensus spectral regions using a clustering tolerance of 20 $cm^{-1}$ (consecutive peaks closer than 20 $cm^{-1}$ were assigned to the same region, whose centre was defined as the mean position of all its peaks). Regions supported by all four models were retained as consensus features, providing a criterion that does not depend on a single model for identifying spectral features consistently associated with the reference phenotypes. Additional methodological details, mathematical definitions and implementation procedures are provided in the Supplementary Methods.

# Acknowledgements

We acknowledge E.N.M Cirillo for constructive and insightful discussions. C. Durastanti was supported by Sapienza University of Rome, Bandi di Ateneo (grants RG1241907D2FF327 and RM123188F69A66C1).

# Author contributions

V.M. and A.L. designed the experiments; A.C. fabricated the substrates, V.M, M.L and G.G. performed the experiments; V.M, A.L., M.L and C.D analysed the data; C.D. developed the statistical methods and performed statistical analysis; V.M, C.D, A.L and M.L wrote the manuscript; all authors revised the manuscript; V.M supervised the study.

# Competing interests

The authors declare no competing financial interests.

# Data and Code availability

The data and Code that support the findings of this study are available from the corresponding author upon reasonable request.

# Supplementary material to “A DNA biomechanics-based Raman platform tracks the dynamics of macrophage activation”

## S1 Theoretical and Computational Framework for Multi-Model Raman Trajectory Analysis

### *Overview and Methodological Rationale*

Label-free surface-enhanced Raman spectroscopy generates high-dimensional spectral profiles in which neighbouring Raman wavenumbers are strongly correlated and biologically relevant variation can be distributed across multiple bands rather than confined to isolated peak shifts [1,2]. For genomic DNA, these spectral differences may reflect changes in molecular conformation and interactions with the nanostructured substrate [3].

The statistical objective was to quantify how spectra acquired at intermediate LPS-stimulation times aligned with three fixed reference phenotypes: Monocytes, M0 macrophages, and M1 macrophages. This reference-anchored formulation avoids using intermediate-time spectra to define the classification space. Instead, supervised models were trained exclusively on the static reference spectra, and the intermediate-time spectra were subsequently projected into the fitted models.

Because high-dimensional spectral classification can depend on assumptions about covariance structure, decision boundaries, and latent-variable extraction, four complementary supervised approaches were considered: PCA-LDA, PCA-multinomial logistic regression, PCA-QDA, and PLS-DA [4-10]. The first three approaches combine unsupervised PCA with distinct generative or discriminative classification rules, whereas PLS-DA derives supervised latent components from the association between spectral predictors and phenotype labels.

Concordance among the resulting model-specific trajectories was used as a robustness assessment of the reference-anchored temporal patterns. It does not establish a unique biological mechanism, but evaluates whether the principal temporal features are stable across alternative statistical formulations. The following sections describe the data structure, model fitting, cross-validation, temporal summaries, and model-specific spectral-importance analyses.

### *S1.1 Spectral Matrix Formulation and Reference-Anchored Preprocessing*

Each observation was a Raman spectrum acquired at one spatial position within a Raman map; it was therefore treated as a spectrum-level observation and not as an individual cell. Each spectrum was represented as a row vector $x_i \in \mathbb{R}^p$, evaluated on a common grid of $p = 1738$ Raman wavenumbers.

The statistical analysis used three static reference phenotypes,

$$\mathcal{C} = \{\text{Monocytes,M0,M1}\},$$

represented by spectral matrices $X^{(c)} \in \mathbb{R}^{(n_c \times p)}$, where $n_c$ denotes the number of spectra in phenotype c. The M0 reference group comprised PMA-differentiated macrophages collected before LPS stimulation ($t = t_0 = 0\text{h}$), whereas the M1 reference group comprised fully polarized macrophages collected after 24 h of LPS exposure ($t = t_{\text{fin}} = 24\text{h}$). Monocytes were included as a third reference phenotype.

Intermediate LPS-stimulation time points were treated as time-resolved query datasets, $X(t) \in \mathbb{R}^{(n_t \times p)}$, with

$$t \in \mathcal{T} = \{4,8,12,13,14,15,16,17,18,20\}\text{h}.$$

The spectra supplied to the statistical workflow were analyzed on their common wavenumber grid. No baseline correction or intensity normalization was applied to the exported spectra (see main Methods); the number of spectra per condition is reported in Table S1. The resulting spectral matrices were used directly for model fitting, with no further filtering, exclusion of spectra, or group- or time-specific recentering at this stage.

**Table S1.** Number of Raman spectra analysed for each condition.

| Condition | Role in the analysis | Spectra (n) |
| --- | --- | --- |
| Monocytes | Reference | 2010 |
| M0 (0 h) | Reference | 2026 |
| M1 (24 h) | Reference | 2072 |
| 4 h | Time point | 2008 |
| 8 h | Time point | 2016 |
| 12 h | Time point | 2040 |
| 13 h | Time point | 2000 |
| 14 h | Time point | 3077 |
| 15 h | Time point | 3047 |
| 16 h | Time point | 3039 |
| 17 h | Time point | 2044 |
| 18 h | Time point | 2088 |
| 20 h | Time point | 2052 |

The reference-anchored framework was implemented by fitting each classifier exclusively on the pooled reference matrix,

$$X_{\text{ref}} = \left[X^{(\text{Monocytes})}; X^{(\text{M0})}; X^{(\text{M1})}\right],$$

with corresponding class labels $y_i \in \mathcal{C}$. Dimensionality-reduction transformations and classifier parameters were estimated from the reference data only. Spectra acquired at intermediate time points were subsequently projected into the fitted reference space without retraining the models or using time-resolved spectra to redefine the latent coordinates. Consequently, the inferred temporal trajectories describe changes in the affinity of intermediate spectra for fixed Monocyte, M0, and M1 reference states (Figure S1).

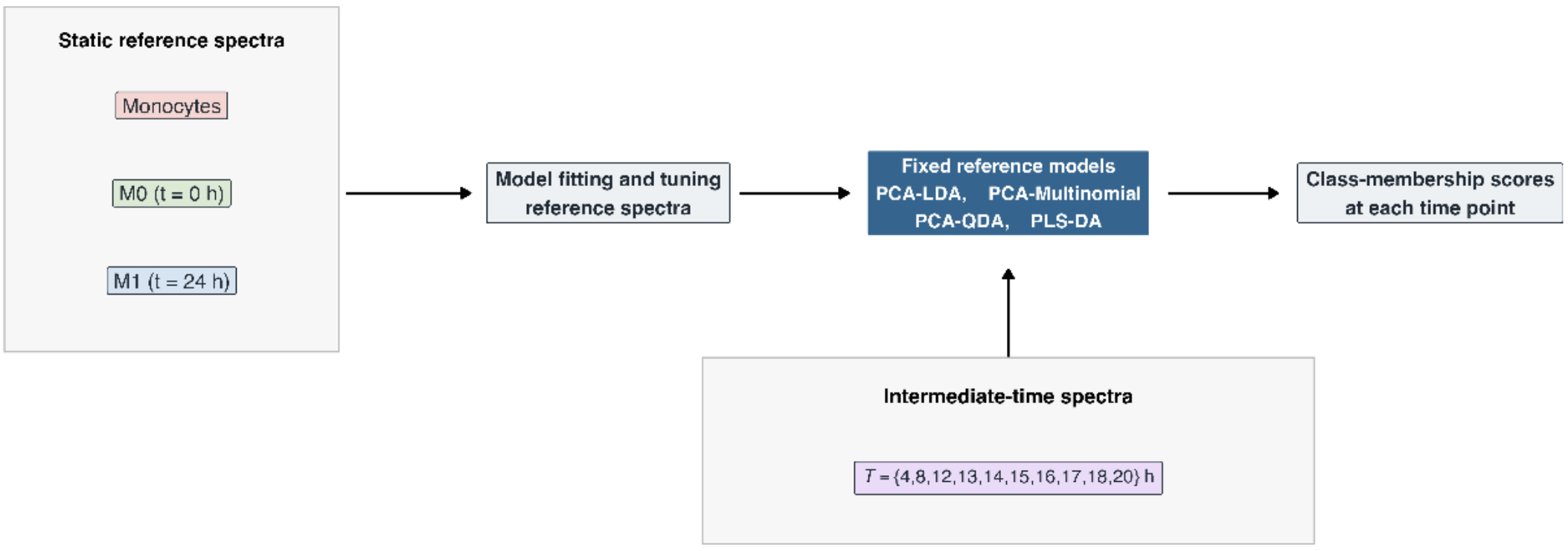

**Figure S1.** Reference-anchored analytical workflow. Raman spectra from Monocytes, unstimulated M0 macrophages ($t = 0$ h), and fully polarized M1 macrophages ($t = 24$ h) were used as static reference data to fit and tune PCA-LDA, PCA-Multinomial, PCA-QDA, and PLS-DA models. Spectra acquired at intermediate LPS-stimulation time points (4-20 h) were projected into the fixed reference models without retraining, yielding model-derived class-membership scores for reconstruction of the temporal trajectory.

### *S1.2 Dimensionality Reduction and Supervised Classification Architectures.*

To assess whether phenotypic classification depended on a specific modelling assumption, we applied four complementary supervised classification strategies to the static reference spectra. Three approaches first reduced the dimensionality of the spectral data by Principal Component Analysis (PCA) and then applied distinct classification rules: Linear Discriminant Analysis (LDA), multinomial logistic regression, or Quadratic Discriminant Analysis (QDA). The fourth approach, Partial Least Squares Discriminant Analysis (PLS-DA), extracted latent variables directly from the association between spectral variation and phenotype labels.

Let $X_{\text{ref}} \in \mathbb{R}^{(N_{\text{ref}} \times p)}$ denote the pooled reference spectral matrix, where $N_{\text{ref}} = n_{\text{Monocytes}} + n_{\text{M0}} + n_{\text{M1}}$, with corresponding phenotype labels $y_i \in \mathcal{C}$. All models were fitted and tuned exclusively on these static reference data. Spectra acquired at intermediate time points were retained as query data and were not used to estimate model parameters, latent variables, or tuning parameters.

### *PCA-Based Classifiers*

Let $x_{i,j}$ denote the intensity of spectrum $i$ at wavenumber $j$, where $i = 1, \ldots, N_{\text{ref}}$ indexes the reference spectra and $j = 1, \ldots, p$ indexes the Raman wavenumbers. For each wavenumber $j$, the mean and standard deviation were estimated from the pooled reference dataset:

$$\overline{x}_{\text{ref},j} = \frac{1}{N_{\text{ref}}} \sum_{i=1}^{N_{\text{ref}}} x_{i,j},$$

$$\text{s}_{\text{ref},j} = \sqrt{\frac{1}{N_{\text{ref}} - 1} \sum_{i=1}^{N_{\text{ref}}} \left(x_{i,j} - \overline{x}_{\text{ref},j}\right)^2}.$$

Each reference spectrum was then standardized feature-wise as:

$$\tilde{x}_{i,j} = \frac{x_{i,j} - \overline{x}_{\text{ref},j}}{\text{s}_{\text{ref},j}}.$$

The same reference-derived means and standard deviations were retained to standardize the intermediate-time spectra. Thus, no information from the query datasets contributed to scaling or dimensionality reduction.

Let $\tilde{x}_i = \left(\tilde{x}_{i,1}, \ldots, \tilde{x}_{i,p}\right)$ denote the standardized row vector for spectrum $i$. For a PCA model retaining $k$ components, let $V_k \in \mathbb{R}^{(pxk)}$ denote the corresponding loading matrix. The associated latent score vector is:

$$z_i = \tilde{x}_i V_k,$$

where $z_i \in \mathbb{R}^k$ contains the coordinates of spectrum $i$ in the $k$-dimensional PCA space. The same loading matrix was used to project each standardized intermediate-time spectrum.

The same PCA decomposition of the reference data was used for LDA, multinomial logistic regression and QDA; only the number of retained components, selected independently for each classifier, differed. For simplicity, the model-specific index is omitted in the notation below.

### *PCA-Linear Discriminant Analysis*

For PCA-LDA, the latent score vector $z_i$ of each reference spectrum was modelled as arising from a class-conditional multivariate Gaussian distribution:

$$z_i \mid C = c \sim \mathcal{N}_k(\mu_c, \Sigma),$$

where $c \in \mathcal{C}$ denotes the reference phenotype, $\mu_c \in \mathbb{R}^k$ is the class-specific mean score vector, and $\Sigma \in \mathbb{R}^{(kxk)}$ is the covariance matrix pooled across the reference phenotypes.

The mean score vector for class $c$ was estimated as

$$\mu_c = \frac{1}{n_c} \sum_{i:y_i=c} z_i.$$

The pooled within-class covariance matrix was estimated as:

$$\Sigma = \frac{1}{N_{\text{ref}} - |\mathcal{C}|} \sum_{c \in \mathcal{C}} \sum_{i:y_i=c} (z_i - \mu_c)(z_i - \mu_c)^T.$$

Thus, LDA allows the three reference phenotypes to have distinct mean positions in PCA space, while assuming that their within-class covariance structure is shared. Empirical class frequencies were used as prior probabilities, with $\pi_c = n_c/N_{\text{ref}}$.

For a spectrum with score vector $z$, the class-specific linear discriminant function was:

$$\delta_c^{\text{LDA}}(z) = z^T \Sigma^{(-1)} \mu_c - (1/2) \mu_c^T \Sigma^{(-1)} \mu_c + \log(\pi_c).$$

Model-based posterior class probabilities were then obtained by softmax normalization across the three reference phenotypes

$$P_{\text{LDA}}(C = c|z) = \frac{\exp[\delta_c^{\text{LDA}}(z)]}{\sum_{g \in \mathcal{C}} \exp\left[\delta_g^{\text{LDA}}(z)\right]}.$$

The resulting posterior probabilities quantify the relative affinity of each spectrum for the Monocyte, M0, and M1 reference distributions under the LDA model.

### *PCA-Multinomial Logistic Regression*

PCA-multinomial logistic regression was used as a discriminative alternative to LDA. Rather than modelling the class-conditional distribution of the latent scores, this approach directly modelled class-membership probabilities as a function of the PCA score vector $z_i$.

Using one reference class $c_0$, the log-odds for each remaining phenotype $c \in \mathcal{C} \setminus \{c_0\}$ were defined as:

$$\log \left[ \frac{P_{\text{Mult}}(C = c \mid z_i)}{P_{\text{Mult}}(C = c_0 \mid z_i)} \right] = \beta_{0,c} + z_i^T \beta_c$$

where $\beta_{0,c}$ is the class-specific intercept and $\beta_c \in \mathbb{R}^k$ is the vector of regression coefficients associated with the k PCA scores.

Equivalently, let $\eta_c(z_i) = \beta_{0,c} + z_i^T \beta_c$ denote the linear predictor for class $c$, with $\eta_{c_0}(z_i) = 0$ for the reference class. Class probabilities were obtained through softmax normalization:

$$P_{\text{Mult}}(C = c|z_i) = \frac{\exp[\eta_c(z_i)]}{\sum_{g \in \mathcal{C}} \exp\left[\eta_g(z_i)\right]}.$$

Unlike LDA, multinomial logistic regression does not assume Gaussian class-conditional distributions or a common covariance structure across phenotypes. Class probabilities are estimated directly from the position of each spectrum in the PCA space. The resulting probabilities quantify the relative affinity of each spectrum for the Monocyte, M0, and M1 reference classes under a discriminative log-linear model.

### *PCA-Quadratic Discriminant Analysis*

PCA-QDA extends LDA by allowing each reference phenotype to have its own covariance structure in the PCA space. The latent score vector $z_i$ was modelled as:

$$z_i \mid (C = c) \sim \mathcal{N}_k(\mu_c, \Sigma_c),$$

where $\mu_c \in \mathbb{R}^k$ is the mean score vector and $\Sigma_c \in \mathbb{R}^{(kxk)}$ is the covariance matrix estimated for phenotype $c$.

Thus, unlike LDA, QDA allows both the mean position and the within-class dispersion of the Monocyte, M0, and M1 reference spectra to differ. With empirical class prior $\pi_c$, the class-specific discriminant function was:

$$\delta_c^{\text{QDA}}(z) = -(1/2) \log|\Sigma_c| - (1/2)(z - \mu_c)^T \Sigma_c^{(-1)} (z - \mu_c) + \log(\pi_c).$$

Model-based posterior probabilities were obtained by softmax normalization across the three phenotypes:

$$P_{\text{QDA}}(C = c|z) = \frac{\exp\left[\delta_c^{\text{QDA}}(z_i)\right]}{\sum_{g \in \mathcal{C}} \exp\left[\delta_g^{\text{QDA}}(z_i)\right]}.$$

Because the covariance matrix is phenotype-specific, QDA produces quadratic decision boundaries in PCA space. It therefore provides a more flexible generative model than LDA when the reference phenotypes differ not only in their mean spectral signatures but also in their internal dispersion.

### *Partial Least Squares Discriminant Analysis*

PLS-DA was included as a supervised alternative to the PCA-based classifiers. Whereas PCA identifies directions of maximal spectral variance without using phenotype labels, PLS-DA derives latent variables from the joint structure of the spectral matrix and the class-membership matrix

Reference phenotypes were encoded in a binary response matrix $Y_{\text{ref}} \in \{0,1\}^{(N_{\text{ref}} \times 3)}$, whose three columns corresponded to Monocytes, M0, and M1. The spectral predictors were standardized using parameters estimated from the reference dataset. PLS-DA then extracted $A$ latent components that maximized the covariance between spectral variation and the encoded phenotype labels.

For each component a, the latent score vector was obtained as:

$$t_a = X_{(a-1)} w_a,$$

where $X_{(a-1)}$ is the deflated predictor matrix and $w_a$ is the spectral weight vector for component $a$. Components were extracted sequentially, with each component capturing spectral variation associated with differences among the three reference phenotypes.

For a query spectrum, the fitted PLS-DA model produced a vector of continuous class predictions:

$$\hat{y}_i = \left(\hat{y}_{i,\mathrm{Monocytes}}, \hat{y}_{i,\mathrm{M0}}, \hat{y}_{i,\mathrm{M1}}\right).$$

Because these raw predictions may be negative and do not necessarily sum to one, negative values were set to zero and the remaining values were normalized:

$$q_{i,c} = \frac{\max\left(0, \hat{y}_{i,c}\right)}{\sum_{g \in \mathcal{C}} \max\left(0, \hat{y}_{i,g}\right)}.$$

The resulting $q_{i,c}$ values were used as non-negative normalized class-membership scores. Spectra for which all three raw predictions were non-positive, if any, retained zero scores, so that their components do not sum to one. They provide a representation comparable with the three-class outputs of the other models but should not be interpreted as calibrated posterior probabilities.

### *S1.3 Hyperparameter Selection via Stratified 10-Fold Cross-Validation*

The number of retained latent components was treated as a model-complexity parameter and was selected independently for each classifier by stratified 10-fold cross-validation on the pooled reference dataset. Candidate dimensionalities were defined as:

$$\mathcal{K} = 2,3,\ldots,100.$$

Reference spectra were partitioned into $F = 10$ mutually exclusive folds, stratified according to the three phenotype labels. The same fold allocation was used for all candidate dimensionalities and classifiers. Let $I_f$ denote the validation indices for fold $f = 1,\ldots,10$, and $I_{-f}$ the complementary training indices.

For each candidate dimensionality $k \in K$ and each fold $f$, all model-estimation steps were performed exclusively on the training partition $I_{-f}$. For the PCA-based models, feature-wise centering and scaling parameters and PCA loading vectors were estimated from the training spectra only. The held-out spectra in $I_f$ were then transformed using these training-derived parameters before classification. Similarly, for PLS-DA, predictor scaling and latent-component estimation were performed using the training partition only. This procedure ensured that no information from a validation spectrum contributed to the estimation of the corresponding transformation or classifier.

For PCA-LDA, PCA-multinomial logistic regression, and PCA-QDA, fold-specific classification accuracy was calculated as:

$$A_m(k,f) = \frac{1}{n_f} \sum_{i \in I_f} I\left[y_i = \hat{y}_i^{(m,k,f)}\right],$$

where $m$ identifies the classifier, $n_f$ is the number of spectra in validation fold $f$, $y_i$ is the observed phenotype label, $\hat{y}_i^{(m,k,f)}$ is the predicted class label, and $I[\cdot]$ is the indicator function. Mean cross-validated accuracy was then calculated as:

$$\overline{A_m}(k) = \frac{1}{F}\sum_{f=1}^{F} A_m(k,f).$$

For each PCA-based classifier, the selected dimensionality was:

$$\hat{k}_m = argmax_{k\in\mathcal{K}}\overline{A_m}(k)$$

For PLS-DA, the response was represented by the binary class-membership matrix $Y$. At each fold and candidate number of PLS components A, prediction error was quantified using the root-mean-square error across all held-out spectra and response columns:

$$\mathrm{RMSE(A,f)} = \sqrt{\frac{1}{n_f\ |\mathcal{C}|}\sum_{\mathrm{i}\in \mathrm{I_f}}\sum_{\mathrm{c}\in\mathcal{C}}\left(\mathrm{Y_{i,c}} - \widehat{\mathrm{Y}}_{\mathrm{i,c}}^{(\mathrm{A,f})}\right)^2}$$

The selected number of PLS components was:

$$\hat{A} = argmin_{A\in\mathcal{K}}\overline{\mathrm{RMSE}}(A),$$

where $\overline{\mathrm{RMSE}}(A)$ is the mean fold-specific $\mathrm{RMSE}$ across the 10 validation folds. PLS-DA classification accuracy, obtained from the class with the largest raw predicted response, was also recorded for descriptive comparison but was not used as the component-selection criterion. The $\mathrm{RMSE}$ was calculated from the raw continuous PLS predictions, before non-negative clipping and normalization.

After selecting the optimal dimensionality for each architecture, the final PCA-LDA, PCA-multinomial, PCA-QDA, and PLS-DA models were refitted on the complete reference dataset and subsequently applied to the intermediate-time spectra.

Cross-validation was conducted at the spectrum level. Therefore, the resulting internal validation metrics quantify discrimination among held-out spectra, rather than independent generalization to unseen Raman maps or biological replicates.

### *S1.4 Supervised Pseudotime, Temporal Directionality, and Spectrum-Level Heterogeneity*

For each trained model $m \in \text{LDA,Multinomial,QDA,PLS-DA}$, spectra acquired at intermediate time point $t \in \mathcal{T}$ were processed using the fixed transformations and parameters estimated from the reference dataset. Let $r_{i,m}(t) = \left[r_{i,m,c}(t)\right]_{(c\in\mathcal{C})}$ denote the resulting three-component class-membership vector for spectrum $i$ at time $t$.

For PCA-LDA, PCA-multinomial logistic regression, and PCA-QDA, $r_{i,m,c}(t)$ corresponds to the model-based posterior probability of class $c$. For PLS-DA, $r_{i,m,c}(t)$ corresponds to the non-negative normalized class-membership score defined in Section S1.2. In all cases, the three components sum to one, except for PLS-DA spectra with no positive raw prediction (Section S1.2).

### *Supervised Pseudotime*

For each spectrum, supervised pseudotime was defined as the difference between its M1 and Monocyte class-membership values:

$$PT_{i,m}(t) = r_{i,m,\text{M1}}(t) - r_{i,m,\text{Monocytes}}(t).$$

The pseudotime range is therefore bounded between -1 and 1. Negative values indicate a stronger Monocyte-like than M1-like assignment, positive values indicate a stronger M1-like than Monocyte-like assignment, and values close to zero indicate either comparable assignments to the two endpoint phenotypes or a predominant M0 assignment, since the M0 membership does not enter the score.

The mean pseudotime at time t was calculated across the n_t spectra acquired at that time point:

$$\overline{PT}_m(t) = \frac{1}{n_t} \sum_{i=1}^{n_t} PT_{i,m}(t).$$

The standard deviation, median, and interquartile range of spectrum-level pseudotime values were additionally calculated at each time point to summarize within-time-point dispersion.

### *Inter-Model Trajectory Concordance*

Agreement among the four classifiers was assessed by comparing their mean pseudotime trajectories across the ordered sequence of $M = 10$ intermediate time points. Pairwise Spearman rank correlations and Pearson correlations were calculated between the vectors:

$$[\overline{PT}_m(t_1), \ldots, \overline{PT}_m(t)(t_M)],$$

and

$$[\overline{PT}_{m'}(t_1), \ldots, \overline{PT}_{m'}(t_M)].$$

These correlations quantify agreement in the temporal ordering and linear profile of the model-specific mean pseudotime trajectories.

### *Temporal Directionality*

For consecutive ordered time points, the change in mean pseudotime was defined as

$$d_{m,r} = \overline{PT}_m(t_{r+1}), \ldots, \overline{PT}_m(t_r),$$

for $r = 1, \ldots, M - 1$.

The mean increment was calculated as:

$$\bar{d}_m = \frac{1}{M-1}\sum_{r=1}^{M-1} d_{m,r}.$$

A normalized net-directionality index was defined as:

$$D_m = \frac{\sum_{r=1}^{M-1} d_{m,r}}{\sum_{r=1}^{M-1} | d_{m,r} |}.$$

$D_m$ ranges from -1 to 1. Positive values indicate a net increase in mean pseudotime over the observed temporal sequence, whereas negative values indicate a net decrease. The number of positive increments was also reported.

A Monte Carlo sign-flip test was used to assess whether the observed mean increment differed from that expected under a sign-symmetric null distribution (B = 10,000 sign configurations; random seed 2024). For each model, $B = 10000$ null trajectories were generated by independently multiplying the absolute observed increments by Rademacher random signs:

$$\bar{d}_m^{(b)} = \frac{1}{M-1}\sum_{r=1}^{M-1} \varepsilon_r^{(b)} | d_{m,r} |,$$

where $\varepsilon_r^{(b)} \in \{-1,1\}$ with equal probability. A two-sided empirical p-value was calculated as:

$$p_m = \frac{1}{B}\sum_{b=1}^{B} I[|\bar{d}_m^{(b)}| \geq |\bar{d}_m|].$$

This test evaluates directional asymmetry in the aggregate mean pseudotime trajectory across the $M - 1$ observed temporal increments. With nine increments, the test has limited power and its results are reported descriptively. Results for all classifiers are reported in Table S2.

**Table S2.** Temporal directionality of the mean pseudotime trajectories and Monte Carlo sign-flip test (B = 10,000).

| Classifier | Mean increment | Total net change | D | Positive increments | p (sign-flip) |
| --- | --- | --- | --- | --- | --- |
| PCA-LDA | 0.1303 | 1.1723 | 0.2135 | 5/9 | 0.6554 |
| PCA-Multinomial | 0.1558 | 1.4020 | 0.2285 | 6/9 | 0.6014 |
| PLS-DA | 0.0949 | 0.8542 | 0.1932 | 6/9 | 0.6621 |
| PCA-QDA | 0.2102 | 1.8916 | 0.2368 | 6/9 | 0.5819 |

### *Spectrum-Level Entropy and Pseudotime Variance*

For each spectrum, class-membership uncertainty was quantified using Shannon entropy:

$$H_{i,m}(t) = -\sum_{c \in \mathcal{C}} r_{i,m,c}(t)\, log_2\, r_{i,m,c}(t),$$

with the convention that $0 \times \log_2(0) = 0$. Mean entropy and its standard deviation were then calculated across spectra at each time point.

Within-time-point pseudotime dispersion was quantified as the sample variance:

$$\mathrm{Var}[PT_m(t)] = \frac{1}{n_t - 1} \sum_{i=1}^{n_t} \left( PT_{i,m}(t) - \overline{PT}_m(t) \right)^2.$$

Entropy and pseudotime variance summarize uncertainty and heterogeneity across spectra pooled at each experimental time point. These quantities are spectrum-level descriptive measures and do not represent single-cell measurements or independent biological-replicate variability.

## *S1.5 Model-Specific Wavenumber Importance and Consensus Peak Detection*

To relate the fitted latent-space models to the original Raman wavenumber axis, a non-negative wavenumber-importance profile was derived separately for each classifier. These profiles quantify the relative contribution of each wavenumber to the fitted model; they are descriptive importance measures and do not represent inferential tests or p-values.

Let $V_m \in \mathbb{R}^{(p \times k_m)}$ denote the PCA loading matrix for PCA-based model $m$, where $k_m$ is the model-specific number of retained principal components. Each PCA-based importance profile combined the absolute loading of wavenumber $j$ on component $q$ with the magnitude of the corresponding model coefficient.

### *PCA-LDA*

For PCA-LDA, let $A \in \mathbb{R}^{(k_{\mathrm{LDA}} \times 2)}$ denote the matrix of LDA scaling coefficients. The component-level discriminant weight was defined as:

$$a_q = \sqrt{\sum_{l=1}^{2} A_{q,l}^2}.$$

The raw importance of wavenumber $j$ was then calculated as:

$$\tilde{w}_{j,\mathrm{LDA}} = \sqrt{\sum_{q=1}^{k_{\mathrm{LDA}}} \left( V_{\mathrm{LDA},j,q} a_q \right)^2}.$$

Thus, wavenumbers with high absolute PCA loadings on components strongly weighted by the LDA discriminant functions received higher importance.

### *PCA-Multinomial Logistic Regression*

For PCA-multinomial logistic regression, let B denote the matrix of non-intercept multinomial regression coefficients associated with the PCA scores. The component-level coefficient magnitude was defined as:

$$b_q = \sqrt{\sum_{c \in \mathcal{C}} B_{c,q}^2}.$$

The raw importance of wavenumber j was calculated as:

$$\tilde{w}_{j,\text{Mult}} = \sqrt{\sum_{q=1}^{k_{\text{Mult}}} \left(V_{\text{Mult},j,q} b_q\right)^2}.$$

This quantity emphasizes wavenumbers loading strongly on principal components with large multinomial regression coefficients.

*PCA-Quadratic Discriminant Analysis*

For the PCA-QDA model, the component-level weight was defined as the sample standard deviation of the class-specific mean scores along each retained principal component. Specifically, for principal component $q$, let $\mu_{\text{Monocytes},q}$, $\mu_{\text{M0},q}$, and $\mu_{\text{M1},q}$ denote the mean scores of the three reference phenotypes. The corresponding weight was computed as

$$u_q = \sqrt{\frac{\left(\mu_{\text{Monocytes},q} - \mu_{\text{M0},q}\right)^2 + \left(\mu_{\text{Monocytes},q} - \mu_{\text{M1},q}\right)^2 + \left(\mu_{\text{M0},q} - \mu_{\text{M1},q}\right)^2}{6}}.$$

This quantity measures the dispersion of the three class-specific mean scores along principal component $q$, thereby assigning larger weights to components along which the reference phenotypes exhibit greater separation in their mean scores. The resulting component-level weights were then back-projected onto the original wavenumber grid using the PCA loading matrix. The raw wavenumber importance was defined as

$$\tilde{w}_{j,\text{QDA}} = \sqrt{\sum_{q=1}^{k_{\text{QDA}}} \left(V_{\text{QDA},jq} u_q\right)^2}.$$

This procedure quantifies the contribution of the PCA loading structure associated with components exhibiting greater separation among class means. It does not incorporate the class-specific covariance matrices used by the QDA classifier and should therefore be interpreted as a mean-separation-based spectral importance measure rather than a comprehensive measure of QDA discriminative contribution.

*PLS-DA Variable Importance in Projection*

For PLS-DA, variable importance was quantified using Variable Importance in Projection (VIP) scores. Let $T_a$ denote the score vector, $W_a$ the spectral loading-weight vector, and $Q_a$ the response loading vector for PLS component $a$. The response-related contribution of component a was defined as:

$$\mathrm{SSY}_a = \left(\sum_i T_{i,a}^2\right)\left(\sum_{c \in \mathcal{C}} Q_{c,a}^2\right).$$

The VIP score for wavenumber j was calculated as:

$$\mathrm{VIP}_j = \sqrt{\frac{p \sum_{a=1}^{A} \mathrm{SSY}_a \, W_{j,a}^2}{\sum_{a=1}^{A} \mathrm{SSY}_a}},$$

where A is the selected number of PLS components.

*Normalization of Importance Profiles*

Each raw importance profile was independently rescaled to the interval [0, 1] by min-max normalization:

$$w_{j,m} = \frac{\widetilde{w}_{j,m} - \min_l \widetilde{w}_{l,m}}{\max_l \widetilde{w}_{l,m} - \min_l \widetilde{w}_{l,m}}$$

This normalization enables comparison of the relative position of wavenumbers within each model-specific profile but does not make their absolute magnitudes directly comparable across models.

*Automated Consensus Peak Detection*

For each normalized importance profile, candidate peaks were identified as local maxima satisfying:

$$w_{j,m} > w_{(j-1),m} \text{ and } w_{j,m} \geq w_{(j+1),m}.$$

Only peaks at or above the 90th percentile of the model-specific normalized importance profile were retained. Candidate peaks were processed in decreasing order of importance; a candidate was retained only when it was at least 15 $cm^{-1}$ away from every previously retained peak from the same model.

All retained peaks from the four classifiers were pooled and ordered by wavenumber. Consensus clusters were formed by consecutive-peak single-linkage grouping with a linkage tolerance of 20 $cm^{-1}$. Therefore, two neighbouring peaks were assigned to the same cluster when their wavenumber difference did not exceed 20 $cm^{-1}$.

A cluster was retained as a consensus discriminative Raman band only when it contained peaks from all four classifiers. For each consensus band, the central wavenumber was calculated as the mean of the contributing peak positions; the minimum and maximum peak positions defined the reported spectral range. When a classifier contributed more than one peak to the same consensus cluster, the peak with the highest importance was retained for model-specific reporting. The mean normalized importance reported for each band is the average of the normalized importance values of all its peaks; it is a descriptive summary, not directly comparable in absolute terms across models.

## S1.6 Computational Implementation and Software Environment

All statistical analyses were performed using R (version 4.4.1) within the RStudio integrated development environment [11]. Principal component analysis (PCA) was performed using the `prcomp` function from the `stats` package. Stratified 10-fold cross-validation was implemented using the `createFolds` function from the `caret` package [12]. PCA-LDA and PCA-QDA models were fitted using the `lda` and `qda` functions, respectively, from the `MASS` package [13].

PCA-multinomial logistic regression was implemented using the `multinom` function from the `nnet` package [13]. The model was fitted by maximum likelihood without additional regularization. PLS-DA was performed using the `plsr` function from the `pls` package [14], with the default kernel-based PLS algorithm.

Pseudotime summarization, temporal-increment calculations, sign-flip tests, entropy estimation, and spectral peak detection and clustering were implemented using base R functions and custom code. Data manipulation was performed using `dplyr`, `tidyr`, and `reshape2` [15,16], while visualizations were generated using `ggplot2` and `scales` [17,18]. Random resampling and permutation procedures were conducted using explicitly specified random seeds (221981 for the cross-validation folds and 2024 for the sign-flip test).